\documentclass[twocolumn, twocolappendix]{aastex701}
\graphicspath{{./}{figures/}}

\usepackage{subcaption}
\usepackage{amsmath}

\DeclareCaptionLabelFormat{continued}{#1~#2 (Continued)}
\usepackage{gensymb}

\begin{document}

\title{The Pressure-dependent Weather on the Cold, Planetary-mass Companion, Ross 458c}

\author[0009-0001-7661-3108]{Jared Bull}
\affiliation{Department of Physics and Astronomy, Johns Hopkins University, Baltimore, MD 21218, USA}
\email[show]{jbull3@jh.edu}
\correspondingauthor{Jared Bull}

\author[0000-0003-0192-6887]{Elena Manjavacas}
\affiliation{AURA for the European Space Agency (ESA), ESA Office, Space Telescope Science Institute, 3700 San Martin Drive, Baltimore, MD, 21218 USA}
\affiliation{Department of Physics and Astronomy, Johns Hopkins University, Baltimore, MD 21218, USA}
\email[]{}

\author[0000-0003-2446-8882]{Paulo Miles-Pa\'ez}
\affiliation{Centro de Astrobiolog\'ia, CSIC-INTA, Camino Bajo del Castillo s/n, 28692 Villanueva de la Ca\~nada, Madrid, Spain}
\email[]{}

\author[0000-0001-5254-6740]{Natalia Oliveros-Gomez}
\affiliation{Department of Physics and Astronomy, Johns Hopkins University, Baltimore, MD 21218, USA}
\email[]{}

\author[0000-0001-7356-6652]{Theodora Karalidi}
\affiliation{Department of Physics, University of Central Florida, 4111 Libra Dr, Orlando, FL 32816, USA}
\email[]{}

\author[0000-0003-1487-6452]{Ben W. P. Lew}
\affiliation{Bay Area Environmental Research Institute, Moffett Field, CA 94035, USA}
\affiliation{NASA Ames Research Center, Moffett Field, CA 94035, USA}
\email[]{}

\author[0000-0002-3726-4881]{Zhoujian Zhang}
\affiliation{Department of Physics \& Astronomy, University of Rochester, Rochester, NY14627, USA}
\email[]{}

\author[0000-0003-2969-6040]{Yifan Zhou}
\affiliation{University of Virginia, 530 McCormick Road, Charlottesville, VA 22904, USA}
\email[]{}

\author[0000-0003-3714-5855]{Daniel Apai}
\affiliation{Steward Observatory, The University of Arizona, 933 N. Cherry Avenue, Tucson, AZ 85721, USA}
\affiliation{Lunar and Planetary Laboratory, The University of Arizona, 1629 E. University Blvd., Tucson, AZ 85721, USA}
\email[]{}

\author[0000-0003-2278-6932]{Xianyu Tan}
\affiliation{Tsung-dao Lee Institute and School of Physics and Astronomy, Shanghai Jiao Tong University, Shanghai 201210, China}
\email[]{}

\begin{abstract}

\noindent Photometric and spectroscopic variability is ubiquitous in brown dwarfs and planetary-mass objects across all spectral types. Yet, the exact mechanisms that drive variability in late-T brown dwarfs are still unknown. We present the 16.6 hr JWST/NIRSpec spectroscopic monitoring of the T8.0 planetary-mass companion Ross 458c, the first JWST spectroscopic monitoring campaign conducted on a late-T brown dwarf (GO 5226). We characterize the variability within the $0.6-5.3$ $\mu$m coverage, finding variability across the entire spectrum ranging from $0.5-1.9\%$ in amplitude. Within the light curves, we identify a $\sim6$ hr periodic component consistent with findings in \citet{Manjavacas_2019}, along with a $\sim12$ hr component, determining the longer component to likely be the true rotational period. From our results, we estimate a rotational period of $11.20\pm0.59$ hr. We find the periodogram analysis to provide inconsistent results across wavelengths, highlighting the potential limitations of this method for period determination when using bandpass-limited data. Using the k-means clustering algorithm, we identify three distinct variability behaviors, which most likely originate from three atmospheric pressure regimes. From measurements of variability amplitude as a function of wavelength, we find that multiple mechanisms are likely necessary to explain the observed variability, with both patchy clouds and hot spots being potential mechanisms. Additionally, we find enhanced variability between $4.5-5.0$ $\mu$m, which may indicate the presence of an additional unidentified variability mechanism.

\end{abstract}



\keywords{brown dwarfs, planetary atmospheres, atmospheric variability, atmospheric dynamics}

\section{Introduction}

Brown dwarfs, which occupy the mass regime between the least massive stars and the most massive planets, serve as analogs for studying the atmospheres of directly imaged planets as they share similar temperatures, surface gravities, and chemistry \citep{Burrows_2001, Faherty_2016}. The majority of brown dwarfs are found to be isolated or as widely-separated companions, enabling more detailed characterization compared to high-contrast observations of giant planets. Such characterization includes photometric and spectroscopic variability monitoring, which offers insight into the structure and dynamics that shape substellar atmospheres \citep[e.g.][]{Apai_2013, Metchev_2015, Biller_2024}. Monitoring surveys of brown dwarfs have revealed near-infrared (IR) variability amplitudes to peak in strength near the L/T transition, potentially driven by patchy silicate clouds breaking up in their atmospheres \citep{Radigan_2014, Metchev_2015}. L/T transition brown dwarfs also exhibit highly volatile light curves, with amplitudes that can significantly evolve from epoch-to-epoch \citep{Vos_2018, Apai_2021, Zhou_2022, Biller_2024, Chen_2025}.

While variability studies have mainly focused on L/T transition objects, as they are relatively bright and most commonly exhibit high-amplitude modulations \citep{Radigan_2014}, brown dwarfs of all spectral types show photometric or spectroscopic variability to some degree \citep{Radigan_2012, Radigan_2014, Metchev_2015, Cushing_2016, Leggett_2016, Yang_2016, Vos_2022}. This population of known variables also includes late-T dwarfs ($>\rm T5.0$) \citep[e.g.][]{Buenzli_2012, Metchev_2015, Manjavacas_2019, Miles_Paez_2025}. Variable late-T dwarfs frequently exhibit sinusoidal light curves \citep{Buenzli_2012, Yang_2016, Manjavacas_2019, Miles_Paez_2025}, and also appear to be stable across epochs. This stability was first observed from the multi-epoch monitoring campaign of the T6.0/T6.5 dwarf 2MASS J22282889–431026 (2M2228–4310), which revealed a remarkably stable light curve across two years \citep{Buenzli_2012, Yang_2016}. Whether light curve stability is universal for late-T dwarfs is still an open question; however, if confirmed, it may suggest different underlying variability mechanisms from L/T transition brown dwarfs. 

Following the L/T transition, silicate clouds are expected to have sunk below the photosphere in late-T dwarfs \citep{Marley_Ackerman_2001}, making their opacity negligible. Yet, the observations of anomalously red $J-K$ and $J-H$ color and variability across late-T dwarfs hint at clouds being present within their atmospheres. \citet{Morley_2012, Morley_2014} invoked the formation of sulfide and salt clouds within late-T atmospheres to explain their observed spectra and variability. Other mechanisms have also been proposed for driving variability without requiring clouds, including hot spots \citep{Robinson_Marley_2014}, thermochemical instabilities \citep{Tremblin_2016, Tremblin_2020}, and magnetic activity \citep{Hallinan_2015, Faherty_2024}. Whether any of these mechanisms are present within late-T dwarfs remains unexplored.

Spectroscopic variability monitoring probes atmospheric dynamics and vertical structure across multiple layers in the atmosphere \citep{Buenzli_2012, Apai_2013} and is capable of disentangling present variability mechanisms \citep{Biller_2024, McCarthy_2025, Chen_2025, Oliveros-Gomez_2026, OToole_2026}. Different variability mechanisms produce distinct wavelength-dependent behaviors, particularly in variability amplitude, which can be modeled and compared to observations. By capturing a sufficiently wide wavelength coverage that probes both continuum and molecular features, variability monitoring can be sensitive to both cloud- and non-cloud-driven variability \citep{Morley_2014, Biller_2024, Chen_2025}. 

The \textit{James Webb Space Telescope} (JWST) has elevated spectroscopic monitoring with its unprecedented wavelength coverage, sensitivity, and stability with the Near Infrared Spectrograph (NIRSpec) instrument, covering $0.6-5.3$ $\mu$m \citep{Jakobsen_2022}. Such observations have already been carried out on the benchmark binary brown dwarf system WISE J104915.57–531906.1AB (WISE 1049AB) \citep{Biller_2024, Chen_2025, Oliveros-Gomez_2026} and SIMP J013656.5+093347.3 (SIMP 0136+0933) \citep{McCarthy_2025, Nasedkin_2025, Akhmetshyn_2025}, in which both studies concluded that multiple mechanisms are necessary for explaining the observed variability. The sensitivity of JWST can extend this analysis to the late-T dwarf population, aimed at understanding the dominant variability mechanisms present in their atmospheres and how they compare to L/T transition brown dwarfs.

Here, we present the JWST/NIRSpec time-series observations of the T8.0, planetary-mass brown dwarf Ross 458c. This work complements the study from \citet{Manjavacas_2026}, which focuses on the observed variability between $1.1-1.63$ $\mu$m and compares the JWST/NIRSpec light curves with the HST/WFC3 light curves from \citet{Manjavacas_2019} within overlapping wavelength regimes. Zhang et al.~(submitted) also present an atmospheric retrieval analysis of the time-averaged JWST/NIRSpec data. Here, we aim to characterize the spectroscopic variability measured over the full $0.6-5.3$ $\mu$m range and constrain the variability mechanisms within Ross 458c. Section \ref{sec:ross458c} summarizes the known properties of Ross 458c from the literature. Sections \ref{sec:observations} and \ref{sec:datareduc} detail the observation and data reduction methods. In Section \ref{sec:analysis}, we present the time-averaged spectra and light curves, along with an explanation of the methodology for characterizing the light curves and calculating the wavelength-dependent variability amplitudes. Our results are discussed in Section \ref{sec:discussion}, followed by a summary of our conclusions in Section \ref{sec:conclusion}.

\section{Ross 458c} \label{sec:ross458c}

Ross 458c \citep{Goldman_2010, Scholz_2010} is a T8.0 companion to a M0.5/M7.0 binary system, Ross 458AB, at a distance of $11.51\pm0.02$ pc while at an angular separation of 102$''$ ($\sim1173$ AU) \citep{Gaia_Collaboration_2018}. Ross 458c has an anomalously red color of $J-K = -0.21\pm0.06$ compared to other substellar objects of similar spectral type \citep{Goldman_2010, Scholz_2010}. \citet{Burgasser_2010b} set an upper limit to the age of the system at 800 Myr based on the observed rotation rate and H$\alpha$ emission of Ross 458A. They set a lower limit of 150 Myr based on the lack of \ion{Li}{1} absorption and low surface gravity features from the combined AB spectrum. The BANYAN $\Sigma$ tool \citep{Gagne_2018} gives a 99.9\% probability that the Ross 458 system is a field system. \citet{Burgasser_2010b} estimated a metallicity of $0.20\pm0.05$ for Ross 458AB using $V$-band and $K$-band photometry, noting that their obtained value may be overestimated due to the system's young age. \citet{Gaidos_Mann_2014} found a consistent metallicity of $+0.25\pm0.08$ for the primaries using near-IR spectra.

Fits to near-IR spectra of Ross 458c have shown a preference for cloudy models over cloudless models \citep{Burgasser_2010b, Burningham_2010, Morley_2012, Zhang_2021, Gaarn_2023}. \citet{Meynardie_2025} finds evidence for Na$_2$S clouds from an atmospheric retrieval of JWST/NIRSpec data from $0.8-3.1$ $\mu$m ($R\sim2700$). Zhang et al.~(under review) employed a two-column atmospheric retrieval framework on the NIRSpec/PRISM data from $0.8-5.2$ $\mu$m ($R\sim100$), finding evidence for an inhomogeneous atmosphere containing both a Na$_2$S cloud column and a hot spot column with high-altitude KCl clouds. They also derive a bulk metallicity of $[\rm{M/H}]=0.170\pm0.009$, consistent within 1$\sigma$ of the measured metallicity of Ross 458AB. Adopting an age of $150-800$ Myr, Zhang et al.~(under review) used the \texttt{ATMO2020} \citep{Phillips_2020} and \texttt{Sonora Bobcat} \citep{Marley_2021} evolutionary models to estimate the physical properties of Ross 458c, deriving $T_{\rm eff}=718^{+32}_{-34}~\rm K$, $R=1.08\pm0.05~\rm{R_{Jup}}$, $\log{\rm g}=4.45^{+0.15}_{-0.17}$ (cgs), and $M=13.2^{+3.0}_{-4.5}~\rm{M_{Jup}}$. The estimated mass places it at the border of the planetary-mass regime.

\citet{Manjavacas_2019} detected a maximum variability amplitude of $2.62\pm0.02\%$ with HST/WFC3, estimating a rotational period of $6.75\pm1.58$ hr, also detecting a tentative phase shift between the $J$- and $H$-band light curves. They attribute the observed variability to potential heterogeneous sulfide clouds. \citet{Manjavacas_2026} detected a maximum variability amplitude of $1.47\pm0.18\%$ within $1.1-1.63$ $\mu$m using JWST/NIRSpec. They obtain an updated rotational period of $11.57\pm0.09$ hr from light curve fits, suggesting the measured period from \citet{Manjavacas_2019} instead likely represents the second-order harmonic of the rotational period. They compare the light curves from JWST/NIRSpec and HST/WFC3, noting similarities in both shape and amplitude, suggesting this may be the result of stable weather patterns within Ross 458c.

\section{Observations} \label{sec:observations}

Ross 458c was observed as part of JWST Cycle 3 program GO 5226 (PI: Manjavacas) using the NIRSpec instrument. Ross 458c was observed using the Bright Object Time-Series (BOTS) mode during two uninterrupted back-to-back visits lasting 8.3 hr to avoid a data volume limit, for a total of 16.6 hr of observations acquired from UT 17:39:13 on 7 June 2025 to UT 10:35:08 on 8 June 2025. The observations aimed to cover a minimum of $2-3$ rotational periods, based on the period reported by \citet{Manjavacas_2019}. The NIRSpec BOTS observations used the $1.6'' \times 1.6''$ fixed slit aperture (S1600A1), with BOTS being optimized for stable observing conditions and high photometric-precision time-series spectroscopy. No dithering was done to maximize stability. The PRISM/CLEAR filter was used to provide simultaneous coverage from $0.6-5.3$ $\mu$m ($R\sim100$). Ross 458c has a high proper motion ($\mu_{\alpha} = -628.7153$~mas/yr, $\mu_{\delta} = -33.4718$~mas/yr), therefore, to ensure that the target was centered in the S1600A1 slit, observations using the EMIR instrument installed at Gran Telescopio Canarias in La Palma were acquired to obtain precise coordinates of the target prior to JWST observations. During the JWST observations, we used WATA target acquisition with the SUB2048 subarray, F110W filter, and NRSRAPID readout pattern with 3 groups before the first visit, with no target acquisition being performed between visits to minimize the observing gap between visits. However, at the end of the first visit, the telescope returned to the original pointing instead of staying at the corrected pointing following the initial WATA target acquisition. Since target acquisition was not performed at the start of the second visit, the spectral trace was offset by $\sim0.14''$ north of the slit center for the second half of the observations. We discuss in Section \ref{sec:datareduc} how we correct for this offset prior to the analysis. The science observations used the SUB512 subarray and NRSRAPID readout pattern with 300 groups per integration and 440 integrations for each visit, yielding a cadence of 70 s. In total, we obtained 880 spectra during the observations.

\section{Data Reduction} \label{sec:datareduc}

The NIRSpec BOTS data were reduced using the standard BOTS reduction in the JWST STScI pipeline version 1.18.0, Calibration Reference Data System (CRDS) version 12.0.9, and CRDS context file {\tt\string jwst\_1364.pmap}. The data was processed through the pipeline stage 1 ({\tt\string calwebb\_detector1}) with default settings. Stage 2 ({\tt\string calwebb\_spec2}) was also run with default settings, with the addition of the {\tt\string nsclean} step to correct for $1/f$ noise. 

Due to the pointing error during visit 2, there was a shift of the spectral trace on the detector in both the dispersion (x-axis) and cross-dispersion (y-axis) direction of $\sim1$ pixel and $\sim4$ pixels, respectively, during the second half of the observations. For visit 1, the spectral trace is centered on the detector; therefore, the pipeline stage 2 ({\tt\string calwebb\_spec2}) was used with default settings to extract the 1D spectrum with an aperture width of 5 pixels for proper flux calibration, giving the \texttt{\_x1dints} products. For visit 2, the stage 2 1D extraction step is adjusted to account for the cross-dispersion shift by updating the ``ystart'' and ``ystop'' values within the {\tt\string jwst\_nirspec\_extract1d\_0006.json} to recenter the extraction window on the spectral trace while maintaining the same aperture width. The shift in the dispersion direction produced a shift in the wavelength solution for visit 2, requiring manual recalibration. To correct this shift, all of the 1D spectra from visit 2 are cross-correlated with the first integration from visit 1 using the {\tt\string signal.correlate} and {\tt\string signal.correlation\_lags} functions within \texttt{scipy} \citep{scipy}. Using this, we determined the optimal correction to be a shift of one wavelength bin on the visit 2 spectra. This corresponds to a shift between 0.005 and 0.02 $\mu$m depending on wavelength due to the wavelength-dependent resolution of the spectrograph.

\section{Analysis} \label{sec:analysis}

In this section, we present our analysis of the NIRSpec BOTS data. We first present the spectra and normalized light curves of Ross 458c, followed by a discussion of our methods and results for characterizing the variability.

\subsection{Time-averaged Spectra of Ross 458c} \label{subsec:spectra}

In Figure \ref{fig:spectra}, we present the time-averaged spectra of Ross 458c. We identify the following spectral features present in the $0.6-5.3$ $\mu$m spectrum: H$_2$O at $0.8-1.0$ $\mu$m, $1.7-2.1$ $\mu$m, and $2.5-2.9$ $\mu$m. CH$_4$ at $1.6-1.8$ $\mu$m, $2.1-2.7$ $\mu$m, and $3.0-3.8$ $\mu$m. Additionally, combined H$_2$O and CH$_4$ features at $1.0-1.25$ $\mu$m and $1.3-1.6$ $\mu$m are labeled. Notable features from CO$_2$ and CO are also identified at $4.2-4.35$ $\mu$m and $4.5-4.9$ $\mu$m, respectively. \citet{Meynardie_2025} also detected a weak CO$_2$ feature at 2.8 $\mu$m using high-resolution ($R\sim2700$) JWST/NIRSpec data, not labeled here.

\subsection{Light Curves of Ross 458c} \label{subsec:lightcurves}

\begin{figure*}[htb!] 
    \centering
    \includegraphics[width=0.95\textwidth]{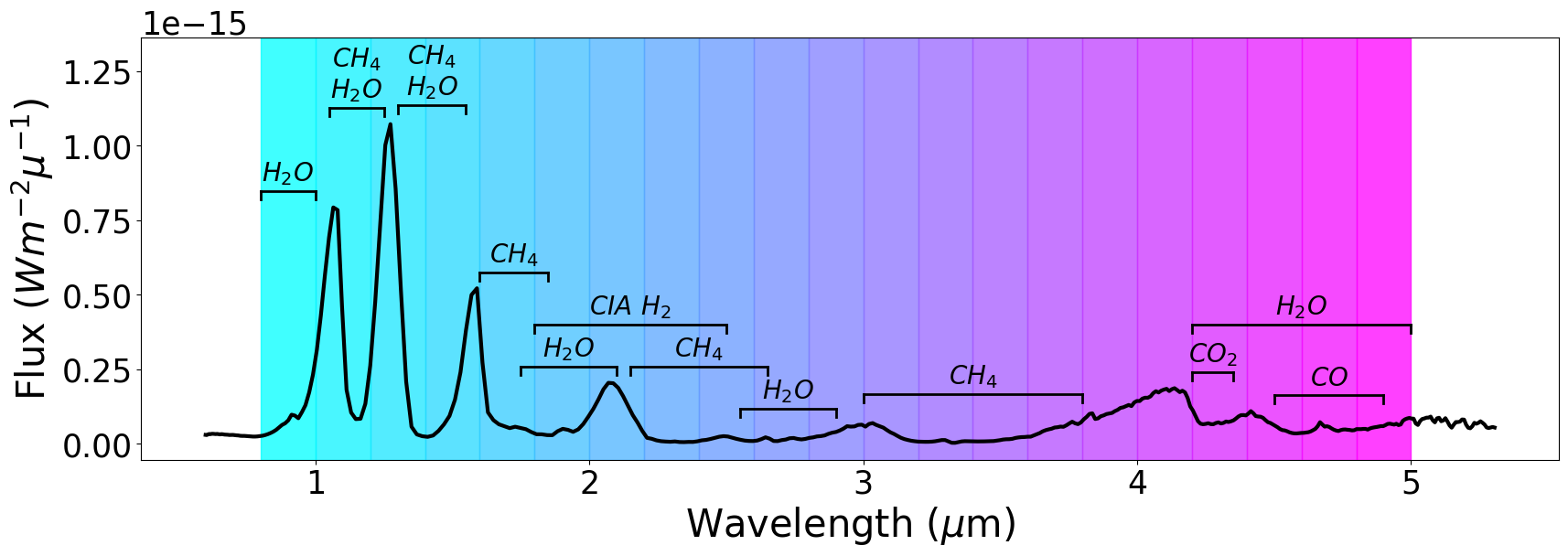}
    \caption{Time-averaged NIRSpec PRISM spectra of Ross 458c. Notable absorption features are indicated by the brackets and their labels. The colored bands represent the 0.2 $\mu$m bins used when creating the light curves used in the analysis.} \label{fig:spectra}
\end{figure*}

\begin{figure*}[htb!]
    \centering
    \includegraphics[width=0.75\textwidth]{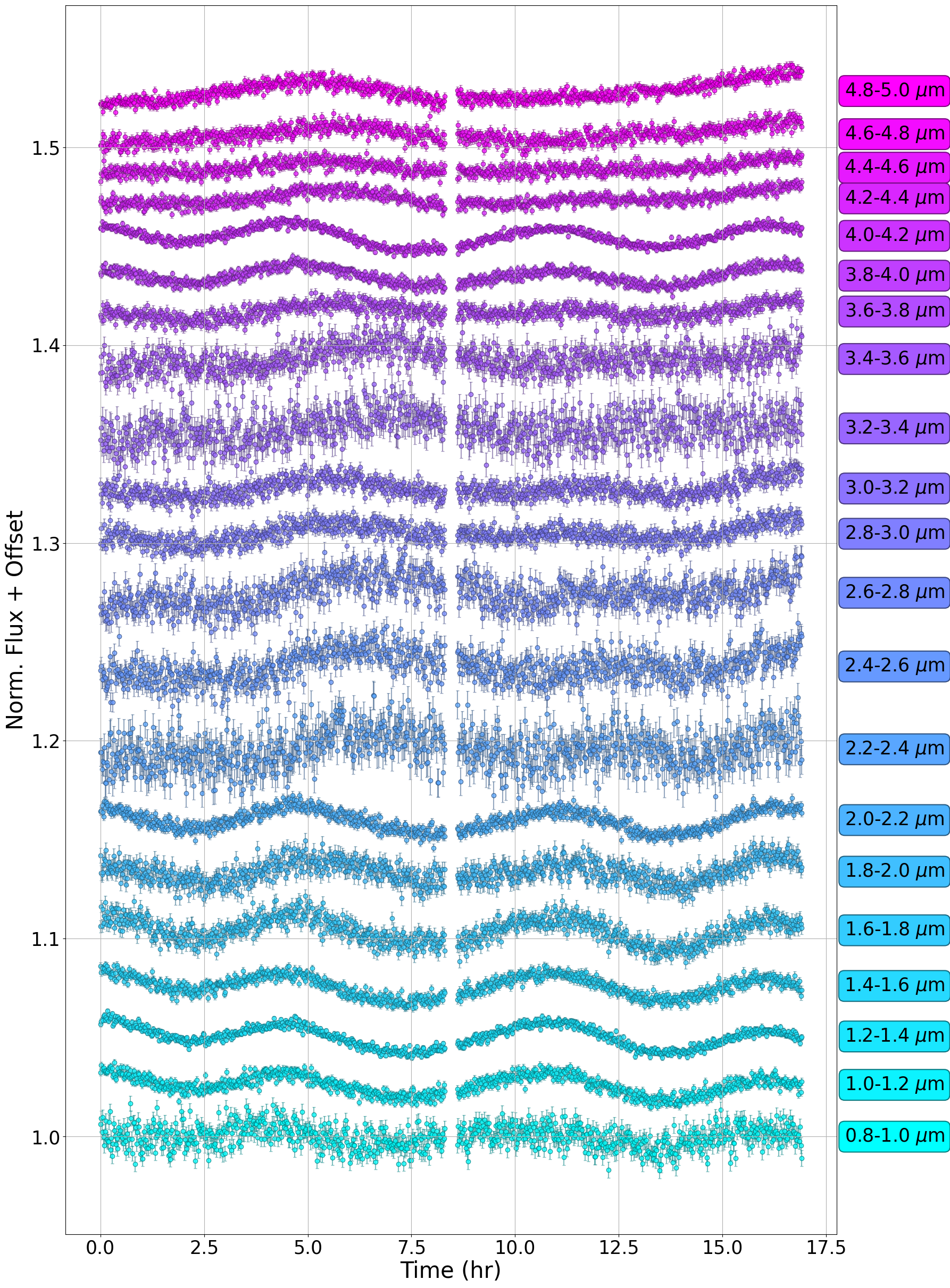}
    \caption{Binned light curves from the NIRSpec PRISM data using 0.2 $\mu$m bins and a cadence of 70 s. The data points within each visit are normalized by their respective median values to highlight relative variations. For some wavelength bins, the error bars are smaller than the plot markers and are not visible.} \label{fig:lc_stack}
\end{figure*} 

We constructed the wavelength-dependent light curves by integrating the flux in the time-resolved NIRSpec spectra within wavelength bins of 0.2 $\mu$m between $0.8-5.0$ $\mu$m, omitting the edges of spectral coverage to avoid potential systematic uncertainties, shown in Figure \ref{fig:lc_stack}. Sections of the spectrum in Figure \ref{fig:spectra} are highlighted in different colors that represent the 0.2 $\mu$m wavelength bins used for creating the light curves. Across all wavelength bins, we achieve a maximum signal-to-noise (S/N) of $\sim215$ between $1.2-1.4$ $\mu$m and a minimum S/N of $\sim37$ between $2.2-2.4$ $\mu$m. We used the {\tt\string scipy.integrate.simpson} function to integrate the flux within each defined bin across all integrations, which properly takes into account the varying widths of each raw wavelength bin. Uncertainties on the binned flux values are calculated by similarly integrating the flux uncertainties within the same defined bin and then dividing the result by the square root of the number of data points within the bin. To account for slight differences in the flux calibration across visits due to offsets in the spectral trace, each half of the light curves are normalized separately using their respective median values. We remove outlier points that are 3 standard deviations outside of the average value of the surrounding data. This results in one data point being removed in the $1.2-1.4$ $\mu$m, $3.0-3.2$ $\mu$m, and $4.8-5.0$ $\mu$m bins. The remaining wavelength bins do not have any data points removed using this method.

\subsection{Measuring the Rotational Period} \label{subsec:period}

In this section, we measure the rotational period of Ross 458c using different methods to corroborate our obtained period. We discuss the different methods employed along with their results.

\subsubsection{Systematics plus Fourier Function Fit} \label{subsubsec:model}

\begin{deluxetable*}{rccccccccc}
\tabletypesize{\scriptsize}
\tablewidth{0pt}
\tablecaption{Nested sampling results of the best-fit values for the preferred Fourier model for each wavelength bin. The quoted values for each parameter are derived from the 50th percentile value from the posterior distribution, and the quoted uncertainties are derived from the 16th and 84th percentiles. \label{tab:fourier_fit}}
\tablehead{
\colhead{Bin ($\mu$m)} & \colhead{$A_1$ $(\times 10^{-3})$} & \colhead{$B_1$ $(\times 10^{-3})$} & \colhead{$P_1$ (hr)} & \colhead{$A_2$ $(\times 10^{-3})$} & \colhead{$B_2$ $(\times 10^{-3})$} & \colhead{$P_2$ (hr)} & \colhead{$A_3$ $(\times 10^{-3})$} & \colhead{$B_3$ $(\times 10^{-4})$} & \colhead{$P_3$ (hr)}
}
\startdata
0.8-1.0 & $-2.16_{-0.36}^{+0.41}$ & $-2.67_{-0.30}^{+0.31}$ & $6.25_{-0.07}^{+0.09}$ & $1.30_{-0.21}^{+0.20}$ & $0.73_{-0.28}^{+0.27}$ & $3.68_{-0.04}^{+0.04}$ & --- & --- & --- \\
1.0-1.2 & $1.87_{-0.14}^{+0.12}$ & $1.51_{-0.15}^{+0.15}$ & $9.74_{-0.12}^{+0.15}$ & $-4.02_{-0.15}^{+0.14}$ & $3.45_{-0.17}^{+0.17}$ & $5.62_{-0.02}^{+0.02}$ & $5.09_{-2.34}^{+1.91}$ & $1.06_{-0.14}^{+0.12}$ & $3.87_{-0.05}^{+0.05}$ \\
1.2-1.4 & $2.93_{-0.11}^{+0.10}$ & $1.96_{-0.14}^{+0.16}$ & $9.97_{-0.09}^{+0.11}$ & $-3.96_{-0.13}^{+0.12}$ & $4.73_{-0.13}^{+0.14}$ & $5.56_{-0.01}^{+0.01}$ & $1.70_{-2.30}^{+2.08}$ & $1.52_{-0.08}^{+0.07}$ & $3.97_{-0.03}^{+0.04}$ \\
1.4-1.6 & $1.25_{-0.44}^{+0.43}$ & $3.06_{-0.25}^{+0.22}$ & $11.65_{-0.35}^{+0.36}$ & $-5.42_{-0.20}^{+0.25}$ & $2.68_{-0.33}^{+0.39}$ & $5.75_{-0.04}^{+0.04}$ & $5.95_{-3.31}^{+2.48}$ & $1.16_{-0.18}^{+0.17}$ & $3.87_{-0.05}^{+0.07}$ \\
1.6-1.8 & $0.23_{-0.35}^{+0.53}$ & $1.35_{-0.30}^{+0.22}$ & $13.10_{-1.23}^{+0.67}$ & $-5.46_{-0.30}^{+0.41}$ & $4.41_{-0.34}^{+0.41}$ & $5.76_{-0.05}^{+0.03}$ & $12.62_{-3.55}^{+2.55}$ & $1.06_{-0.33}^{+0.34}$ & $3.77_{-0.05}^{+0.07}$ \\
1.8-2.0 & $0.94_{-0.58}^{+0.45}$ & $-1.20_{-0.24}^{+0.26}$ & $12.64_{-1.07}^{+0.90}$ & $-1.30_{-0.47}^{+0.57}$ & $4.74_{-0.23}^{+0.26}$ & $5.60_{-0.06}^{+0.05}$ & $10.19_{-3.96}^{+2.41}$ & $0.29_{-0.51}^{+0.54}$ & $3.81_{-0.09}^{+0.14}$ \\
2.0-2.2 & $1.17_{-0.15}^{+0.15}$ & $1.03_{-0.17}^{+0.14}$ & $14.07_{-0.46}^{+0.25}$ & $-4.52_{-0.19}^{+0.21}$ & $4.16_{-0.20}^{+0.25}$ & $5.78_{-0.03}^{+0.02}$ & $3.55_{-3.33}^{+2.43}$ & $1.04_{-0.13}^{+0.12}$ & $3.89_{-0.05}^{+0.08}$ \\
2.2-2.4 & $0.40_{-1.59}^{+1.75}$ & $-6.00_{-0.45}^{+0.50}$ & $12.57_{-0.64}^{+0.70}$ & $3.57_{-0.51}^{+0.48}$ & $2.26_{-0.68}^{+0.63}$ & $5.67_{-0.09}^{+0.09}$ & --- & --- & --- \\
2.4-2.6 & $-2.71_{-0.68}^{+0.76}$ & $-5.25_{-0.47}^{+0.50}$ & $11.28_{-0.27}^{+0.30}$ & $2.07_{-0.46}^{+0.41}$ & $2.75_{-0.37}^{+0.33}$ & $5.76_{-0.07}^{+0.07}$ & --- & --- & --- \\
2.6-2.8 & $-2.79_{-0.68}^{+0.78}$ & $-5.51_{-0.48}^{+0.50}$ & $11.41_{-0.26}^{+0.30}$ & $2.85_{-0.37}^{+0.34}$ & $1.74_{-0.47}^{+0.44}$ & $5.69_{-0.08}^{+0.08}$ & --- & --- & --- \\
2.8-3.0 & $-2.05_{-0.39}^{+0.46}$ & $-2.01_{-0.41}^{+0.45}$ & $10.39_{-0.34}^{+0.38}$ & $-1.18_{-0.42}^{+0.40}$ & $2.71_{-0.19}^{+0.18}$ & $5.75_{-0.07}^{+0.07}$ & --- & --- & --- \\
3.0-3.2 & $1.37_{-0.52}^{+0.49}$ & $-2.96_{-0.17}^{+0.18}$ & $12.24_{-0.40}^{+0.42}$ & $-0.64_{-0.28}^{+0.29}$ & $3.17_{-0.15}^{+0.14}$ & $5.69_{-0.05}^{+0.05}$ & --- & --- & --- \\
3.2-3.4 & $-0.49_{-1.23}^{+1.39}$ & $-4.81_{-0.42}^{+0.49}$ & $12.41_{-0.65}^{+0.74}$ & $2.72_{-0.40}^{+0.36}$ & $0.88_{-0.71}^{+0.68}$ & $6.00_{-0.15}^{+0.17}$ & --- & --- & --- \\
3.4-3.6 & $-2.12_{-0.60}^{+0.67}$ & $-4.06_{-0.43}^{+0.47}$ & $11.39_{-0.33}^{+0.36}$ & $2.49_{-0.28}^{+0.27}$ & $0.85_{-0.45}^{+0.44}$ & $5.70_{-0.10}^{+0.10}$ & --- & --- & --- \\
3.6-3.8 & $-1.25_{-0.36}^{+0.40}$ & $-1.87_{-0.27}^{+0.32}$ & $10.81_{-0.37}^{+0.41}$ & $-0.66_{-0.32}^{+0.30}$ & $2.19_{-0.14}^{+0.12}$ & $5.73_{-0.07}^{+0.07}$ & --- & --- & --- \\
3.8-4.0 & $1.49_{-0.10}^{+0.09}$ & $0.14_{-0.16}^{+0.14}$ & $13.80_{-0.41}^{+0.29}$ & $-3.05_{-0.13}^{+0.15}$ & $3.04_{-0.14}^{+0.15}$ & $5.71_{-0.03}^{+0.02}$ & $4.11_{-1.53}^{+1.19}$ & $0.42_{-0.13}^{+0.12}$ & $3.83_{-0.06}^{+0.08}$ \\
4.0-4.2 & $1.54_{-0.19}^{+0.18}$ & $1.80_{-0.17}^{+0.15}$ & $13.31_{-0.32}^{+0.32}$ & $-4.96_{-0.10}^{+0.11}$ & $2.33_{-0.17}^{+0.19}$ & $5.80_{-0.02}^{+0.02}$ & $4.64_{-1.47}^{+1.18}$ & $0.53_{-0.12}^{+0.12}$ & $3.79_{-0.06}^{+0.07}$ \\
4.2-4.4 & $1.48_{-0.29}^{+0.29}$ & $-2.76_{-0.12}^{+0.13}$ & $11.79_{-0.25}^{+0.27}$ & $-0.20_{-0.18}^{+0.18}$ & $2.05_{-0.09}^{+0.09}$ & $5.76_{-0.05}^{+0.05}$ & --- & --- & --- \\
4.4-4.6 & $1.33_{-0.28}^{+0.28}$ & $-2.25_{-0.13}^{+0.14}$ & $11.85_{-0.29}^{+0.30}$ & $-0.64_{-0.18}^{+0.19}$ & $1.47_{-0.12}^{+0.11}$ & $5.77_{-0.07}^{+0.07}$ & --- & --- & --- \\
4.6-4.8 & $0.61_{-0.46}^{+0.49}$ & $-3.52_{-0.12}^{+0.12}$ & $11.22_{-0.30}^{+0.32}$ & $0.04_{-0.22}^{+0.22}$ & $0.96_{-0.12}^{+0.12}$ & $5.86_{-0.15}^{+0.16}$ & $-6.27_{-1.40}^{+1.94}$ & $-0.33_{-0.23}^{+0.27}$ & $3.45_{-0.07}^{+0.08}$ \\
4.8-5.0 & $3.16_{-0.22}^{+0.22}$ & $-3.69_{-0.16}^{+0.16}$ & $11.81_{-0.14}^{+0.15}$ & $-1.17_{-0.14}^{+0.15}$ & $1.15_{-0.15}^{+0.14}$ & $5.82_{-0.07}^{+0.07}$ & --- & --- & --- \\
\enddata
\tablecomments{$A_n$ and $B_n$ represent the amplitudes for the nth-order sine and cosine terms, respectively, and $P_n$ represents the period for the nth-order Fourier term as described in Equation \ref{eq:fourier}.}
\end{deluxetable*}

\begin{deluxetable*}{rcccc}
\tabletypesize{\scriptsize}
\setlength{\tabcolsep}{10pt} 
\tablewidth{0pt}
\tablecaption{$\Delta$BIC values for the line and Fourier model fitting analysis. Values are relative to the minimum BIC across all models for each wavelength bin. The best-fit model has a $\Delta \mathrm{BIC}=0$, models with higher $\Delta$BIC have weaker support, and $\Delta \mathrm{BIC}>10$ indicates strong evidence against the model. The bold value in each row represents the preferred model for that wavelength bin. \label{tab:BIC_fourier_fit}}
\tablehead{
\colhead{Bin ($\mu$m)} & \colhead{Line} & \colhead{$n=1$} & \colhead{$n=2$} & \colhead{$n=3$}
}
\startdata
0.8-1.0 & 359.80 & 35.84 & \textbf{0.00} & 10.97 \\
1.0-1.2 & 4050.26 & 872.80 & 156.01 & \textbf{0.00} \\
1.2-1.4 & 10880.45 & 3444.71 & 444.16 & \textbf{0.00} \\
1.4-1.6 & 4241.06 & 1312.80 & 151.66 & \textbf{0.00} \\
1.6-1.8 & 2086.20 & 154.34 & 84.74 & \textbf{0.00} \\
1.8-2.0 & 864.96 & 52.71 & 14.64 & \textbf{0.00} \\
2.0-2.2 & 4256.72 & 381.29 & 101.18 & \textbf{0.00} \\
2.2-2.4 & 293.24 & 110.28 & \textbf{0.00} & 3.26 \\
2.4-2.6 & 675.63 & 171.46 & \textbf{2.62} & 0.00 \\
2.6-2.8 & 598.24 & 145.59 & \textbf{1.35} & 0.00 \\
2.8-3.0 & 896.51 & 386.25 & \textbf{0.00} & 10.10 \\
3.0-3.2 & 947.68 & 388.23 & \textbf{1.23} & 0.00 \\
3.2-3.4 & 213.56 & 57.21 & \textbf{0.00} & 44.23 \\
3.4-3.6 & 385.51 & 104.97 & \textbf{0.00} & 17.36 \\
3.6-3.8 & 877.87 & 378.65 & \textbf{0.00} & 15.23 \\
3.8-4.0 & 3655.26 & 357.65 & 34.46 & \textbf{0.00} \\
4.0-4.2 & 8001.17 & 1533.62 & 92.41 & \textbf{0.00} \\
4.2-4.4 & 1527.90 & 535.04 & \textbf{0.00} & 12.89 \\
4.4-4.6 & 855.39 & 244.67 & \textbf{0.00} & 12.29 \\
4.6-4.8 & 1010.74 & 92.19 & 24.50 & \textbf{0.00} \\
4.8-5.0 & 2521.06 & 242.79 & \textbf{0.00} & 2.61 \\
\enddata
\end{deluxetable*}

We first characterize the light curves by fitting them with a truncated Fourier function plus a model that attempts to reproduce potential systematic effects. To account for effects from pointing drift, we simultaneously fit the light curves with the Fourier model and a systematics model as informed from prior works \citep[e.g.][]{Rustamkulov_2022, Rustamkulov_2023, Alam_2025, Teske_2025}. Our systematics model, $S(X,Y,t)$, takes the form:

\begin{equation}
    S(X,Y,t)=p_0 + p_1X+p_2Y+p_3XY+p_4t, \label{eq:sys}
\end{equation}

\noindent where the $X$ and $Y$ inputs are the subpixel coordinates of the spectral trace, and $t$ is time. The $p_0$ parameter accounts for the vertical offset, $p_1$, $p_2$, and $p_3$ model trends related to pointing drift, and $p_4$ fits a linear trend as a function of time to the light curves. The use of a linear trend in our systematics model is motivated by prior JWST transit reductions which reveal wavelength-dependent linear trends in time-series NIRSpec observations, and are assumed to be instrumental \citep[again, e.g.][]{Rustamkulov_2022, Rustamkulov_2023, Alam_2025, Teske_2025}. We identify similar linear trends within our light curves, also exhibiting wavelength-dependent behavior, which may either be due to instrumental systematics or long-term atmospheric evolution that operate at timescales that exceed our observing window \citep[e.g.][]{Biller_2018, Zhou_2022}. The $X$ and $Y$ values are measured using a subpixel cross-correlation of each stage 2 integration with the first integration of the dataset. Due to the jump in the spectral trace position across visits, we normalize the $X$ and $Y$ values by subtracting the position values within each visit from their respective starting values. Our Fourier model, $F(t)$, is adopted from the approach from \citet{Zhou_2022} based on \citet{Apai_2017, Apai_2021}, of the form:

\begin{equation}
    F(t)=1+\sum_{i=1}^{n} \left( A_n\sin\left( \frac{2\pi}{P_n}t \right) + B_n\cos\left( \frac{2\pi}{P_n}t \right) \right), \label{eq:fourier}
\end{equation}

\noindent where $A_n$ and $B_n$ are the amplitudes of the nth-order sine and cosine components, respectively. $P_n$ is the period for each nth-order component. Each light curve is then fit with the full model for up to 3 terms ($n=3$), $f(t)$, given by:

\begin{equation}
    f(t)=S(X,Y,t) \times F(t),
\end{equation}

\noindent by employing dynamic nested sampling via {\tt\string Dynesty} \citep{Speagle_2020}. For the nested sampling, we define the log-likelihood function as:

\begin{equation}
    \ln\mathcal{L}=-\frac{1}{2}\sum_{i}\left(\frac{(d_i-f_i)^2}{\sigma_i^2}+\ln(2\pi\sigma_i^2)\right),
\end{equation}

\noindent where $d_i$, $\sigma_i$, and $f_i$, are the data, error, and model values, respectively, summed across all observation time values. Uniform priors are assumed for each free parameter in the model with the exception of $p_4$, which is given a Gaussian prior centered around the best-fit slope and uncertainty from a linear fit using least-squares minimization. This is done to avoid the sampler from fitting an additional unphysical long-term period to correct for the linear trend. The amplitudes ($A_n$ and $B_n$) are given a uniform prior from $0-0.02$, corresponding to an amplitude of $0-2\%$. The initial period $P_1$ is given a uniform prior between $1-16$ hr, and the subsequent nth-order periods for $n>1$ are given uniform priors that vary $\pm20\%$ around the nth harmonic ($P_1/n$). This approach maintains flexibility while also avoiding issues of degenerate period solutions for more complex models, which may produce unphysical results across wavelength bins. For each wavelength bin, we also separately fit a flat line with the systematics model to compare with the Fourier model fits and test for non-variable wavelengths. We use the Bayesian information criterion (BIC) to determine the best-fitting model, derived as:

\begin{equation}
    \mathrm{BIC} = \chi^{2}_{\rm min} + k\ln(n).
\end{equation}

The $\chi^2_{\rm min}$, $k$, and $n$ parameters are the chi-square value between the best-fit model and data, the number of free parameters, and the number of data points, respectively. This method provides a sufficient balance between model complexity and goodness-of-fit, with lower BIC indicating a more preferable model. Using the difference of BIC between models ($\Delta\mathrm{BIC}$), we employ $\Delta\mathrm{BIC}>10$ as the threshold for preferring a more complex model \citep*{Kass_1995}. Fitting the light curves with $n>3$ Fourier terms retrieves periods that hit the edge of our prior near 16 hr; therefore, we decide to omit model fits of higher complexity even if they produce improved BIC values. The light curves are then corrected by dividing out the best-fit systematics function from the original light curve data. Figure \ref{fig:lc_correc} shows an example light curve before and after correction when applying the systematics model from Equation \ref{eq:sys}. The best-fit values for the systematic function are provided in Table \ref{tab:systematics}. We find the linear trend to be the most influential parameter in the systematics model across wavelength bins, which also varies across wavelengths. Trends from pointing drift are not evident in the light curves. We further discuss the influence of pointing drift within the observed light curves from modeling results in Appendix \ref{appendix:systematics}. Overall, we do not expect pointing drift to influence our period measurements.

\begin{figure*}[htb!]
    \centering
    \includegraphics[width=0.85\textwidth]{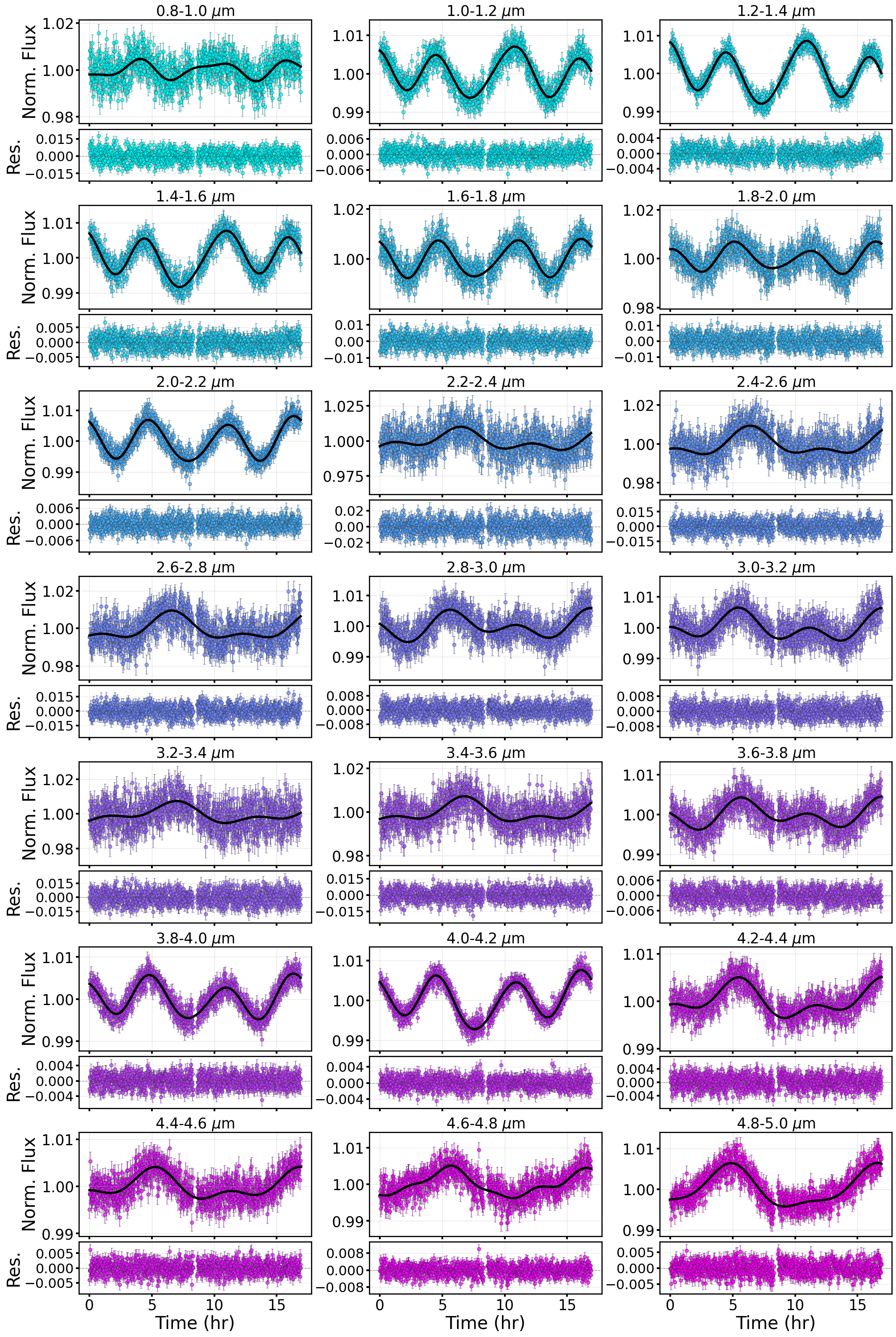}
    \caption{Trend-corrected light curves with their best-fit models overplotted (black line) for each wavelength bin. The residuals for the best-fit models are shown in the subplots underneath each light curve.} \label{fig:fourier_fits}
\end{figure*}

Our best-fit Fourier models and corrected light curves are presented in Figure \ref{fig:fourier_fits}, the best-fit parameters are summarized in Table \ref{tab:fourier_fit}, and the $\Delta\mathrm{BIC}$ values for all models are given in Table \ref{tab:BIC_fourier_fit}. We find that each light curve prefers a Fourier model with either 2 or 3 terms, with no light curves preferring a first-order Fourier model or a flat line. The best-fit models with the highest number of terms are found at the shortest wavelength bins within $1.0-2.2$ $\mu$m, in addition to longer wavelength bins within $3.8-4.2$ $\mu$m, and the $4.6-4.8$ $\mu$m bin. Our best-fitting models generally detect a longer-term period between $10-13$ hr and a shorter-term period between $5-6$ hr. The shorter period detected is consistent with the period obtained in \citet{Manjavacas_2019}, while the longer period we detect aligns with the findings in \citet{Manjavacas_2026}. Within all of the wavelength bins that prefer a third-order Fourier model ($1.0-2.2$ $\mu$m, $3.8-4.2$ $\mu$m, and $4.6-4.8$ $\mu$m), we also detect a period of $\sim3.8$ hr (see Table \ref{tab:fourier_fit}). This period is also detected in the $0.8-1.0$ $\mu$m bin, in which the only other period detected is $\sim6$ hr.

\subsubsection{Lomb-Scargle Periodogram} \label{subsubsec:lombscargle}

\begin{deluxetable*}{rcccccc} 
\tabletypesize{\footnotesize}
\tablewidth{0pt}
\setlength{\tabcolsep}{10pt}
\tablecaption{Primary ($P_1$) and secondary ($P_2$) periods (if applicable) calculated from the Lomb-Scargle (LS), Bayesian-Generalized Lomb-Scargle (BGLS), and Monte Carlo Lomb-Scargle (MCLS) periodograms for each wavelength bin. All periods are in units of hours.\label{tab:periodograms}}
\tablehead{
\colhead{Bin ($\mu$m)} & \colhead{LS ($P_1$)} & \colhead{LS ($P_2$)} & \colhead{BGLS ($P_1$)} & \colhead{BGLS ($P_2$)} & \colhead{MCLS ($P_1$)} & \colhead{MCLS ($P_2$)}
}
\startdata
0.8-1.0 & $6.03 \pm 0.08$ & $3.89 \pm 0.07$ & $6.04 \pm 0.09$ & --- & $6.04 \pm 0.09$ & $3.89 \pm 0.04$ \\
1.0-1.2 & $5.71 \pm 0.03$ & $3.81 \pm 0.04$ & $5.69 \pm 0.02$ & --- & $5.72 \pm 0.02$ & $3.79 \pm 0.01$ \\
1.2-1.4 & $5.71 \pm 0.03$ & $3.79 \pm 0.04$ & $5.69 \pm 0.01$ & --- & $5.72 \pm 0.01$ & $3.79 \pm 0.01$ \\
1.4-1.6 & $5.71 \pm 0.03$ & $3.82 \pm 0.04$ & $5.71 \pm 0.02$ & --- & $5.73 \pm 0.02$ & $3.81 \pm 0.01$ \\
1.6-1.8 & $5.71 \pm 0.03$ & $3.82 \pm 0.04$ & $5.70 \pm 0.03$ & --- & $5.70 \pm 0.02$ & $3.81 \pm 0.01$ \\
1.8-2.0 & $5.63 \pm 0.04$ & $3.81 \pm 0.04$ & $5.63 \pm 0.04$ & --- & $5.62 \pm 0.03$ & $3.79 \pm 0.02$ \\
2.0-2.2 & $5.71 \pm 0.02$ & $3.86 \pm 0.04$ & $5.73 \pm 0.02$ & --- & $5.72 \pm 0.01$ & $3.85 \pm 0.01$ \\
2.2-2.4 & $13.17 \pm 0.42$ & $5.56 \pm 0.12$ & $13.17 \pm 0.43$ & --- & $13.15 \pm 0.45$ & $5.54 \pm 0.15$ \\
2.4-2.6 & $11.10 \pm 0.20$ & $5.78 \pm 0.11$ & $11.11 \pm 0.22$ & --- & $11.17 \pm 0.21$ & $5.73 \pm 0.09$ \\
2.6-2.8 & $11.40 \pm 0.21$ & $5.67 \pm 0.13$ & $11.36 \pm 0.23$ & --- & $11.40 \pm 0.22$ & $5.64 \pm 0.15$ \\
2.8-3.0 & $5.67 \pm 0.05$ & $10.55 \pm 0.19$ & $5.67 \pm 0.04$ & $10.60 \pm 0.16$ & $5.66 \pm 0.03$ & $10.61 \pm 0.12$ \\
3.0-3.2 & $5.75 \pm 0.06$ & $12.05 \pm 0.25$ & $5.74 \pm 0.05$ & --- & $5.72 \pm 0.04$ & $12.11 \pm 0.18$ \\
3.2-3.4 & $12.59 \pm 0.41$ & --- & $12.67 \pm 0.47$ & --- & $12.69 \pm 0.49$ & --- \\
3.4-3.6 & $11.40 \pm 0.26$ & $5.52 \pm 0.14$ & $11.39 \pm 0.30$ & --- & $11.42 \pm 0.29$ & $5.39 \pm 0.18$ \\
3.6-3.8 & $5.71 \pm 0.05$ & $10.82 \pm 0.20$ & $5.70 \pm 0.04$ & $10.84 \pm 0.17$ & $5.70 \pm 0.03$ & $10.86 \pm 0.13$ \\
3.8-4.0 & $5.67 \pm 0.02$ & $3.84 \pm 0.04$ & $5.68 \pm 0.02$ & --- & $5.68 \pm 0.02$ & $3.83 \pm 0.01$ \\
4.0-4.2 & $5.71 \pm 0.02$ & $3.84 \pm 0.04$ & $5.71 \pm 0.01$ & --- & $5.72 \pm 0.01$ & $3.85 \pm 0.01$ \\
4.2-4.4 & $11.88 \pm 0.16$ & $5.75 \pm 0.07$ & $11.83 \pm 0.15$ & --- & $11.84 \pm 0.13$ & $5.73 \pm 0.04$ \\
4.4-4.6 & $11.88 \pm 0.18$ & $5.78 \pm 0.08$ & $11.82 \pm 0.18$ & --- & $11.82 \pm 0.15$ & $5.77 \pm 0.04$ \\
4.6-4.8 & $11.25 \pm 0.14$ & $3.43 \pm 0.05$ & $11.20 \pm 0.15$ & --- & $11.21 \pm 0.13$ & $3.43 \pm 0.02$ \\
4.8-5.0 & $11.71 \pm 0.10$ & $5.78 \pm 0.09$ & $11.79 \pm 0.10$ & --- & $11.81 \pm 0.08$ & $5.77 \pm 0.03$ \\
\enddata
\end{deluxetable*}

\begin{figure}[htb!]
    \centering
    \includegraphics[width=0.95\linewidth]{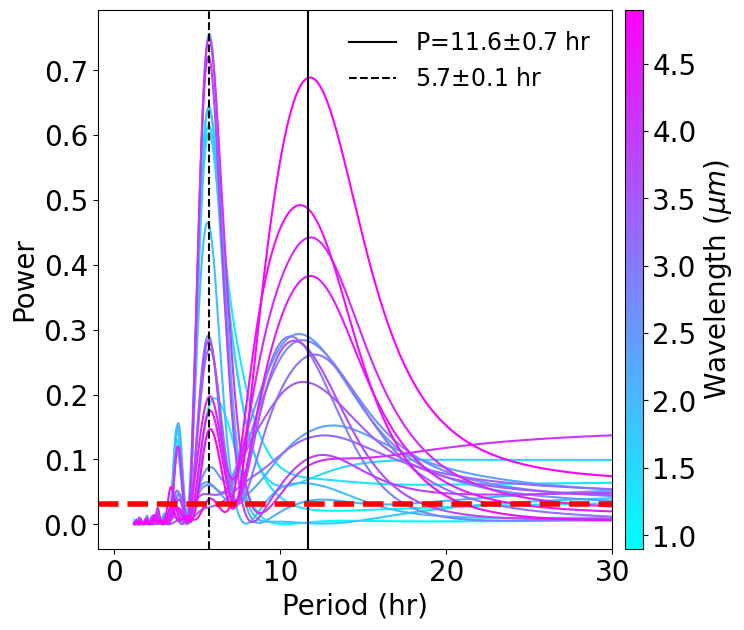}
    \caption{LS periodogram results for all wavelength bins, with the wavelength for each periodogram corresponding to the line color. The 1\% FAP is shown by the red dashed line. The average values of the two identified dominant periodogram peaks are labeled with the solid and dashed black lines.}
    \label{fig:LS_overplot}
\end{figure}

We measured the rotational period using the Lomb-Scargle (LS) periodogram \citep{Lomb_1976, Scargle_1982} on the corrected light curves presented in Figure \ref{fig:fourier_fits}. We ran the LS periodograms using the {\tt\string LombScargle} function within {\tt\string astropy} \citep{astropy_2013, astropy_2018, astropy_2022}. We calculate the 1\% false alarm probability (FAP) using the method as described in \citet{Bauluev_2008}. We measure the two strongest statistically significant peaks (if applicable), with uncertainties estimated using Equation 14 from \citet{Horne_1986}. The detected periods from the periodogram are shown in Table \ref{tab:periodograms}, and an overplot of all of the periodograms is shown in Figure \ref{fig:LS_overplot}. All periodograms show peaks at either $\sim6$ hr or $\sim12$ hr, with many wavelength bins exhibiting both peaks. Shorter wavelength bins within $0.8-2.2$ $\mu$m, along with bins within $3.8-4.2$ $\mu$m, show a strong peak at $\sim6$ hr and a weaker peak at $\sim3.8$ hr. Yet, within these bins, there is either a non-detection of a $\sim12$ hr period, or a weak detection that is less statistically significant than the period detections at $\sim6$ hr and $\sim3.8$ hr. All other wavelength bins show significant peaks at both $\sim6$ hr and $\sim12$ hr, with the exception of the $3.2-3.4$ $\mu$m and $4.6-4.8$ $\mu$m bins, which detect a $\sim12$ hr period but lack a $\sim6$ hr period detection. We separately calculate the average and standard deviation of the detected periods from the $\sim6$ hr and $\sim12$ hr groups, using 7 hr as a cutoff and ignoring peaks at less than 4 hr, in which we obtain values of $5.7\pm0.1$ hr and $11.6\pm0.7$ hr. These values are broadly consistent with the best-fit Fourier models found across a majority of the wavelength bins in Section \ref{subsubsec:model}.

\begin{figure}[htb!]
    \centering
    \includegraphics[width=0.95\linewidth]{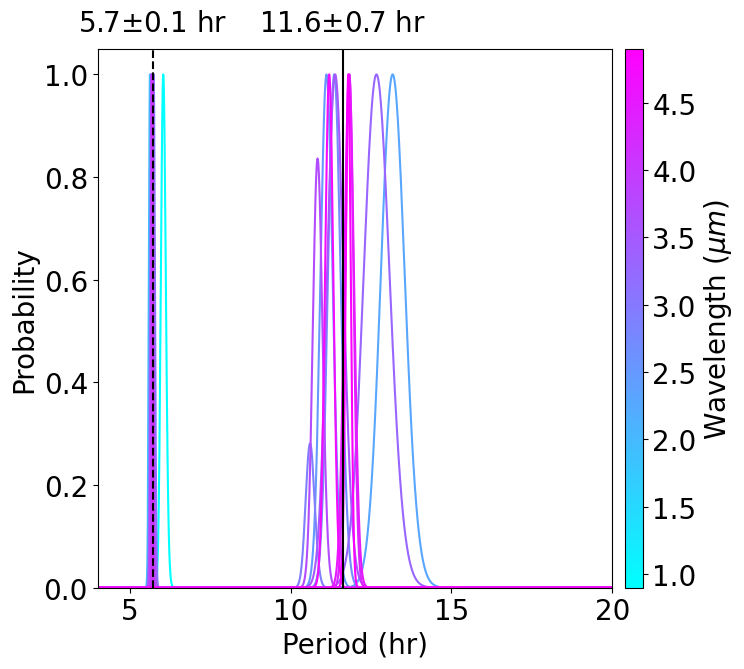}
    \caption{BGLS periodogram results for all wavelength bins, with the wavelength for each periodogram corresponding to the line color. The average values of the two identified dominant periodogram peaks are labeled with the solid and dashed black lines.}
    \label{fig:BGLS_overplot}
\end{figure}

\subsubsection{Bayesian-Generalized Lomb-Scargle Periodogram} \label{subsubsec:BGLS}

We additionally run the Bayesian-Generalized Lomb-Scargle (BGLS) periodogram analysis on our light curves as a comparison to the LS analysis. The BGLS is an extended form of the LS to account for uncertainties, zeropoints, and observational gaps in the light curves, while also providing the relative probabilities between peaks in the LS periodogram. \citet{Mortier_2015} outlines the BGLS, which applies the methodology for the generalized LS (GLS) periodogram \citep{Bretthorst_2001} and the Bayesian LS (BLS) periodogram \citep*{Zechmeister_2009}. Given that this method is designed to account for observation gaps in the data, the BGLS analysis provides an opportunity to explore the extent to which the gap at $\sim8.3$ hr in our dataset influences the LS results. Using the same approach as in Section \ref{subsubsec:lombscargle}, we run the BGLS on each light curve and extract the two strongest statistically significant peaks. To estimate the error, we follow the same approach in \citet{Manjavacas_2018} by fitting a Gaussian to the peaks and citing the mean and full width at half maximum (FWHM) as the period values and their associated uncertainty. The periodograms are shown in Figure \ref{fig:BGLS_overplot}, and the results are summarized in Table \ref{tab:periodograms}. The BGLS similarly detects periods at either $\sim6$ hr or $\sim12$ hr across all wavelength bins. The BGLS typically detects a single period within individual wavelength bins, with the exception of $2.8-3.0$ $\mu$m and $3.6-3.8$ $\mu$m, which detects both periods of $\sim6$ hr and $\sim12$ hr. The BGLS detects only a $\sim6$ hr period at the shortest wavelengths between $0.8-2.2$ $\mu$m, in addition to longer wavelength bins between $3.0-3.2$ $\mu$m and $3.8-4.2$ $\mu$m. The $\sim12$ hr period is detected at intermediate wavelengths between $2.2-2.8$ $\mu$m, and at longer wavelengths between $3.2-3.6$ $\mu$m and $4.2-5.0$ $\mu$m. Separately averaging the detected $\sim6$ hr and $\sim12$ hr period values, we obtain periods of $5.7\pm0.1$ hr and $11.6\pm0.7$ hr, respectively.

\subsubsection{Monte Carlo Lomb-Scargle Periodogram} \label{subsubsec:MCLS}

\begin{figure*}[htb!]
    \centering
    \captionsetup[subfigure]{labelformat=empty}
    \begin{subfigure}[b]{0.49\textwidth}
        \centering
        \includegraphics[width=\textwidth]{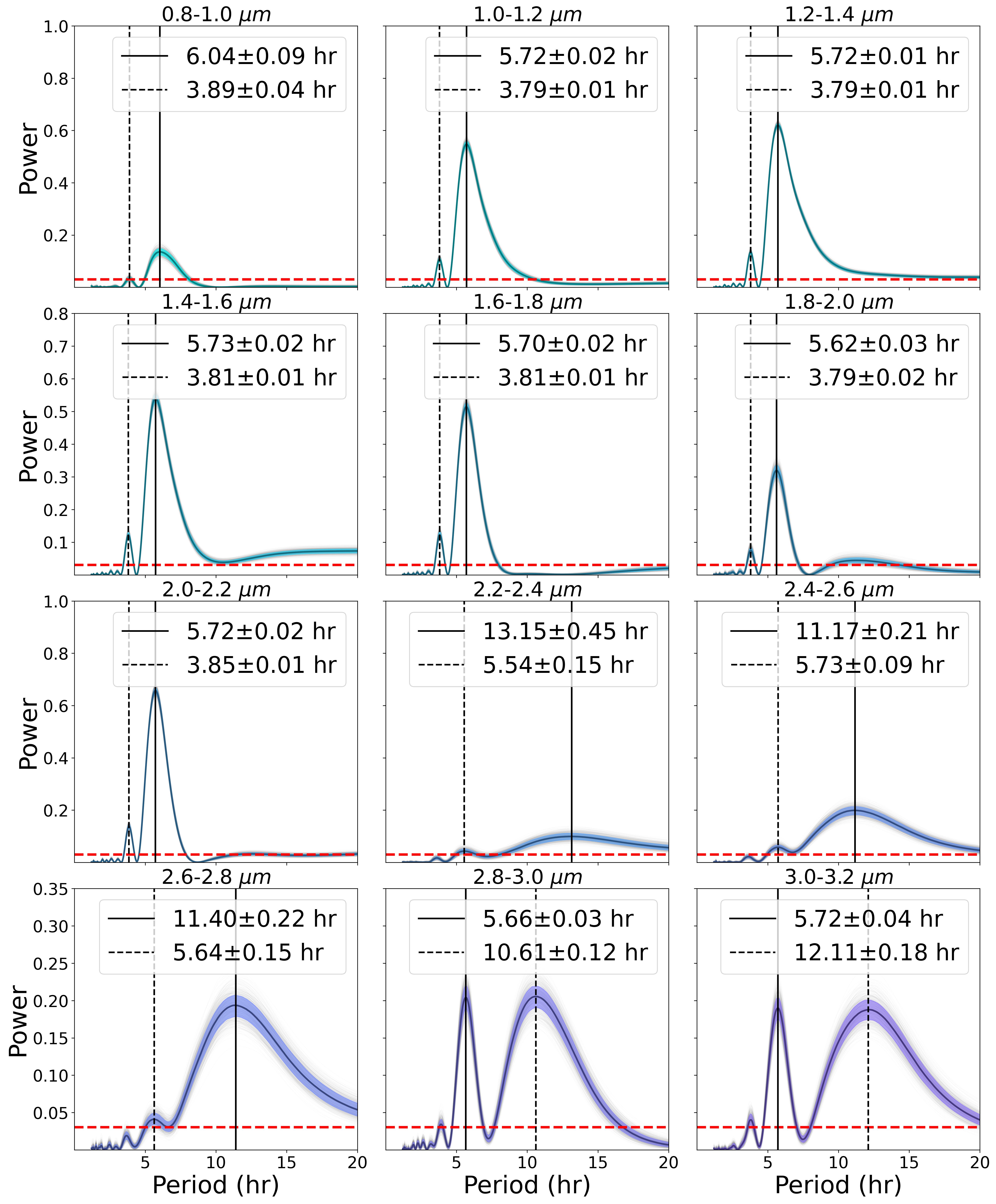}
    \end{subfigure}
    \hfill
    \begin{subfigure}[b]{0.49\textwidth}
        \centering
        \includegraphics[width=\textwidth]{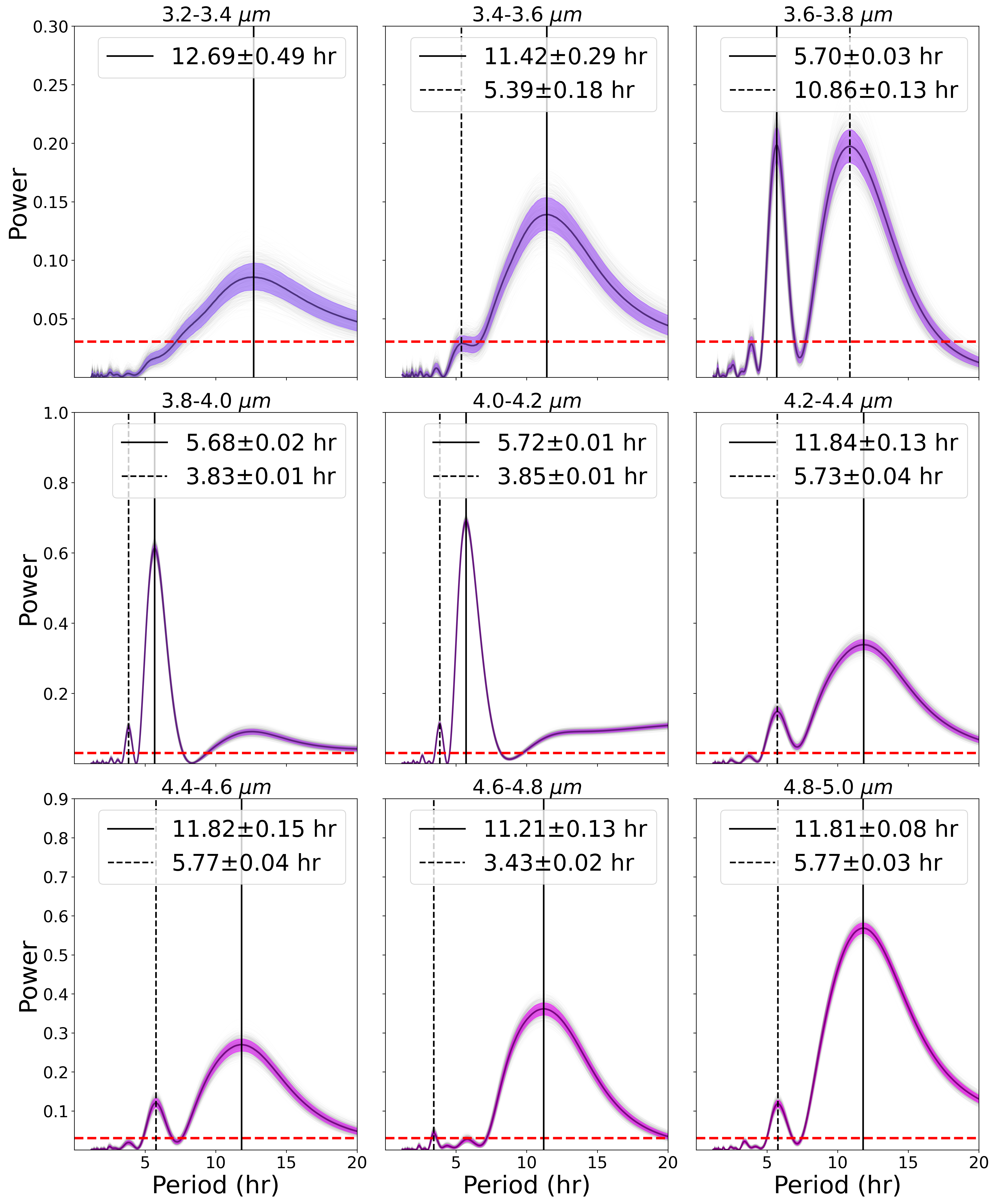}
    \end{subfigure}
    \caption{MCLS results for all wavelength bins, plotting the 50th percentile and shaded to include the 16th and 84th percentiles of the distribution. The 1\% false alarm probability (FAP) is shown by the red dashed line in each subplot. The two most significant peaks (if applicable) are labeled with the solid and dashed black lines.}
    \label{fig:MCLS_grid}
\end{figure*}

As a final approach within our periodogram analysis, we employ a Monte Carlo LS using the method outlined in \citet{Manjavacas_2018}. For each wavelength bin, we generate 1000 synthetic light curves by injecting random Gaussian noise into each data point of the original light curve. The mean and standard deviation of the Gaussian are defined by the measured flux and uncertainty of each original data point, respectively. An LS periodogram is then calculated for every simulated light curve, with the median periodogram power values across all simulations taken as the final periodogram. The results of the Monte Carlo simulation for each wavelength bin are shown in Figure \ref{fig:MCLS_grid}, showing both the 50th percentile values and shaded to include the 1$\sigma$ interval ($16\rm th-84\rm th$ percentiles). We extract the two strongest significant peaks within the periodograms and estimate the uncertainties by using the standard deviation of the periodogram peak values across all the simulations. The results are summarized in Table \ref{tab:periodograms}, where we again detect either a period of $\sim6$ hr or $\sim12$ hr across all wavelength bins. We identify the same trends as the LS in Section \ref{subsubsec:lombscargle}, with the $0.8-2.2$ $\mu$m and $3.8-4.2$ $\mu$m bins detecting only $\sim6$ hr and $\sim3.8$ hr periods, and remaining wavelengths typically detecting both $\sim6$ hr and $\sim12$ hr periods except for the $3.2-3.4$ $\mu$m and $4.6-4.8$ $\mu$m bins. Averaging the detected $\sim6$ hr and $\sim12$ hr periods across all wavelength bins, we find values of $5.7\pm0.1$ hr and $11.7\pm0.7$ hr, respectively.

\subsubsection{Gaussian Processes} \label{subsubsec:GPs}

\begin{deluxetable*}{rccccccc}
\tabletypesize{\footnotesize}
\tablewidth{0pt}
\tablecaption{MCMC results of the best-fit GP model for each wavelength bin. The quoted values for each parameter are derived from the 50th percentile value from the posterior distribution, and the quoted uncertainties are derived from the 16th and 84th percentiles. The $dQ$ parameter is fixed to 0.5 in our sampling, as it is poorly constrained when left as a free parameter, and is not included in the table.\label{tab:GP}}
\tablehead{
\colhead{Bin ($\mu$m)} & \colhead{$\sigma$ $(\times 10^{-3})$} & \colhead{$P_1$ (hr)} & \colhead{$P_2$ (hr)} & \colhead{$\log(Q_0)$} & \colhead{$f$} & \colhead{Jitter $(\times 10^{-3})$} & \colhead{$\mu$}
}
\startdata
0.8-1.0 & $2.90_{-0.60}^{+1.30}$ & $6.59_{-1.08}^{+1.37}$ & $11.33_{-1.08}^{+1.84}$ & $3.22_{-2.63}^{+1.62}$ & $0.33_{-0.25}^{+0.43}$ & $3.30_{-0.20}^{+0.20}$ & $0.9999_{-0.0007}^{+0.0007}$ \\
1.0-1.2 & $6.60_{-1.80}^{+3.40}$ & $10.90_{-0.56}^{+0.66}$ & --- & $6.13_{-0.83}^{+0.95}$ & $0.63_{-0.29}^{+0.25}$ & $1.10_{-0.10}^{+0.10}$ & $0.9997_{-0.0008}^{+0.0008}$ \\
1.2-1.4 & $7.70_{-2.10}^{+3.90}$ & $10.58_{-0.50}^{+0.57}$ & --- & $6.34_{-0.78}^{+0.92}$ & $0.67_{-0.28}^{+0.23}$ & $1.00_{-0.10}^{+0.10}$ & $0.9990_{-0.0008}^{+0.0008}$ \\
1.4-1.6 & $7.30_{-2.00}^{+3.80}$ & $10.88_{-0.51}^{+0.58}$ & --- & $6.37_{-0.79}^{+0.91}$ & $0.66_{-0.28}^{+0.23}$ & $0.00_{-0.00}^{+0.40}$ & $0.9990_{-0.0008}^{+0.0008}$ \\
1.6-1.8 & $6.60_{-1.90}^{+3.10}$ & $5.87_{-0.61}^{+0.83}$ & $10.59_{-0.85}^{+1.02}$ & $4.78_{-1.15}^{+1.08}$ & $0.57_{-0.52}^{+0.32}$ & $1.10_{-0.50}^{+0.30}$ & $0.999_{-0.001}^{+0.001}$ \\
1.8-2.0 & $4.20_{-1.10}^{+2.20}$ & $5.56_{-0.39}^{+0.43}$ & $10.76_{-0.66}^{+0.70}$ & $5.18_{-1.05}^{+1.13}$ & $0.13_{-0.11}^{+0.61}$ & $0.00_{-0.00}^{+0.30}$ & $0.9999_{-0.0005}^{+0.0005}$ \\
2.0-2.2 & $6.50_{-1.70}^{+3.30}$ & $11.20_{-0.49}^{+0.56}$ & --- & $6.20_{-0.83}^{+0.96}$ & $0.73_{-0.28}^{+0.19}$ & $0.50_{-0.50}^{+0.30}$ & $0.9996_{-0.0007}^{+0.0008}$ \\
2.2-2.4 & $5.40_{-1.30}^{+2.40}$ & $10.25_{-1.09}^{+1.08}$ & --- & $5.25_{-1.50}^{+1.48}$ & $0.57_{-0.32}^{+0.29}$ & $4.20_{-0.40}^{+0.40}$ & $1.0002_{-0.0010}^{+0.0009}$ \\
2.4-2.6 & $5.90_{-1.50}^{+2.70}$ & $10.83_{-1.05}^{+1.77}$ & --- & $5.17_{-1.59}^{+1.33}$ & $0.47_{-0.30}^{+0.34}$ & $2.70_{-0.30}^{+0.30}$ & $1.001_{-0.001}^{+0.001}$ \\
2.6-2.8 & $6.70_{-1.70}^{+2.90}$ & $11.18_{-1.46}^{+2.44}$ & --- & $4.22_{-2.12}^{+1.59}$ & $0.43_{-0.29}^{+0.37}$ & $2.80_{-0.30}^{+0.30}$ & $1.001_{-0.002}^{+0.002}$ \\
2.8-3.0 & $4.20_{-1.10}^{+2.20}$ & $11.26_{-0.64}^{+0.74}$ & --- & $6.27_{-1.36}^{+1.21}$ & $0.51_{-0.31}^{+0.32}$ & $1.20_{-0.20}^{+0.20}$ & $1.0005_{-0.0005}^{+0.0005}$ \\
3.0-3.2 & $4.40_{-1.20}^{+2.10}$ & $11.33_{-0.66}^{+0.87}$ & --- & $6.01_{-1.06}^{+1.10}$ & $0.61_{-0.32}^{+0.27}$ & $1.60_{-0.20}^{+0.20}$ & $1.0006_{-0.0006}^{+0.0006}$ \\
3.2-3.4 & $4.20_{-1.10}^{+2.10}$ & $11.28_{-1.27}^{+2.15}$ & --- & $5.14_{-1.96}^{+1.55}$ & $0.30_{-0.21}^{+0.38}$ & $3.80_{-0.30}^{+0.30}$ & $1.0004_{-0.0009}^{+0.0008}$ \\
3.4-3.6 & $4.70_{-1.30}^{+2.60}$ & $10.90_{-0.68}^{+1.00}$ & --- & $6.27_{-1.41}^{+1.25}$ & $0.34_{-0.22}^{+0.37}$ & $2.30_{-0.30}^{+0.30}$ & $1.0007_{-0.0006}^{+0.0006}$ \\
3.6-3.8 & $3.30_{-0.90}^{+1.70}$ & $11.34_{-0.54}^{+0.61}$ & --- & $6.61_{-1.30}^{+1.21}$ & $0.49_{-0.30}^{+0.33}$ & $1.00_{-0.20}^{+0.10}$ & $1.0004_{-0.0003}^{+0.0004}$ \\
3.8-4.0 & $4.50_{-1.20}^{+2.30}$ & $11.25_{-0.35}^{+0.37}$ & --- & $6.89_{-0.85}^{+0.95}$ & $0.73_{-0.28}^{+0.20}$ & $0.20_{-0.20}^{+0.30}$ & $0.9998_{-0.0004}^{+0.0004}$ \\
4.0-4.2 & $5.90_{-1.60}^{+3.00}$ & $11.17_{-0.54}^{+0.54}$ & --- & $6.24_{-0.84}^{+0.96}$ & $0.69_{-0.32}^{+0.22}$ & $0.00_{-0.00}^{+0.10}$ & $0.9996_{-0.0007}^{+0.0007}$ \\
4.2-4.4 & $3.70_{-0.90}^{+1.80}$ & $12.01_{-1.08}^{+1.90}$ & --- & $5.25_{-1.39}^{+1.33}$ & $0.38_{-0.26}^{+0.37}$ & $0.50_{-0.50}^{+0.20}$ & $1.0004_{-0.0007}^{+0.0008}$ \\
4.4-4.6 & $2.90_{-0.80}^{+1.60}$ & $11.71_{-0.75}^{+1.16}$ & --- & $6.08_{-1.13}^{+1.15}$ & $0.35_{-0.23}^{+0.37}$ & $0.70_{-0.20}^{+0.20}$ & $1.0002_{-0.0004}^{+0.0004}$ \\
4.6-4.8 & $3.40_{-0.80}^{+1.30}$ & $11.47_{-1.79}^{+2.79}$ & --- & $3.93_{-1.42}^{+1.44}$ & $0.30_{-0.22}^{+0.40}$ & $1.10_{-0.10}^{+0.10}$ & $1.0001_{-0.0009}^{+0.0010}$ \\
4.8-5.0 & $5.10_{-1.20}^{+2.30}$ & $13.22_{-1.66}^{+1.84}$ & --- & $4.51_{-1.38}^{+1.24}$ & $0.13_{-0.10}^{+0.29}$ & $0.30_{-0.30}^{+0.30}$ & $1.000_{-0.001}^{+0.001}$ \\
\enddata
\end{deluxetable*}

\begin{figure*}[htb!]
    \centering
    \includegraphics[width=0.85\textwidth]{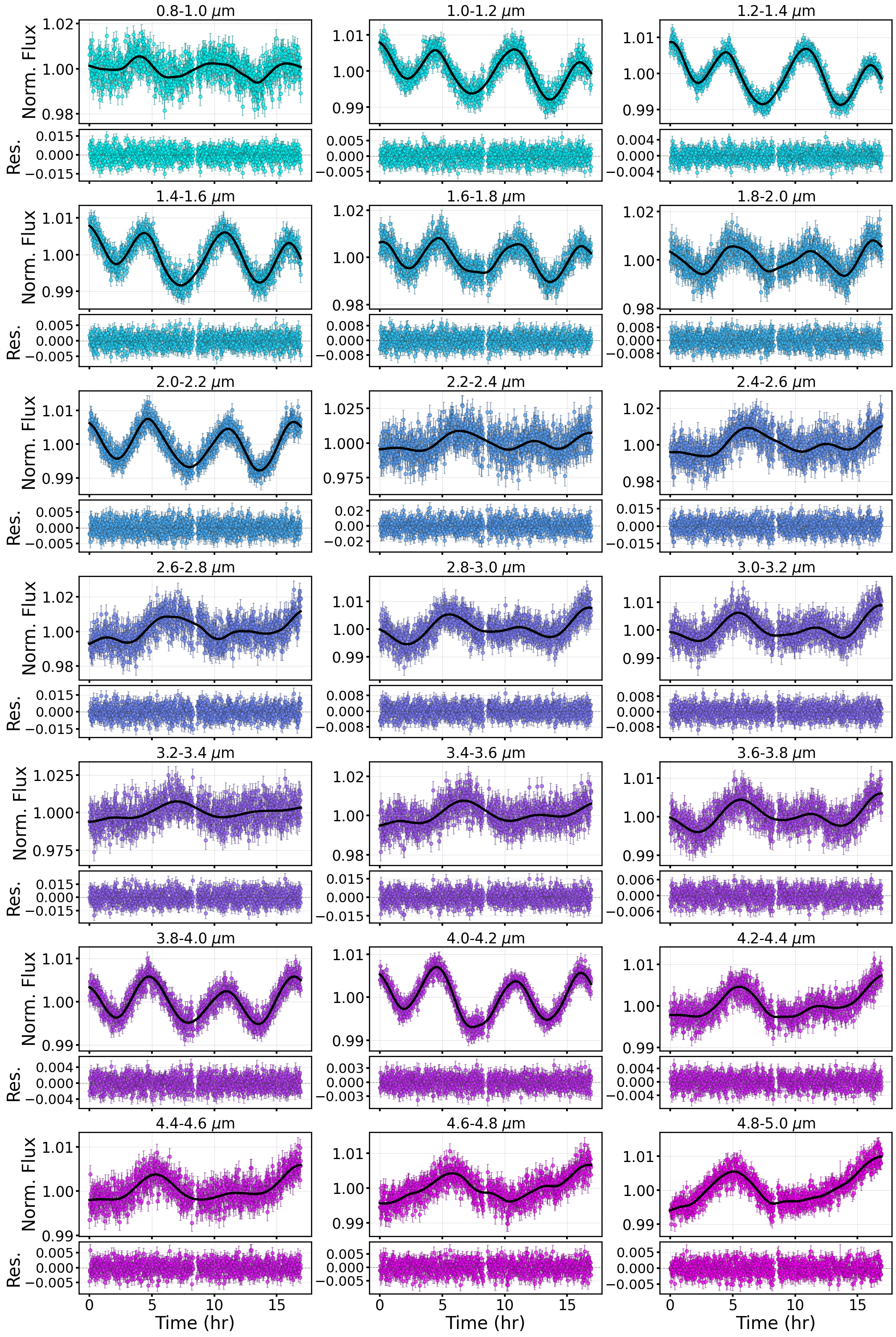}
    \caption{Uncorrected light curves with their best-fit GP models overplotted (black line) for each wavelength bin. The residuals for the best-fit models are shown in the subplots underneath each light curve.} \label{fig:GP_fit}
\end{figure*}  

Following our initial modeling analysis in Section \ref{subsubsec:model}, which applied a systematics correction function alongside a Fourier model, we reattempt to model the original uncorrected light curves using Gaussian Processes (GPs). GPs offer the flexibility of simultaneously modeling correlated noise and other deterministic processes within the data while also modeling physical effects. They are shown to be effective in modeling brown dwarf light curves, particularly suited for fitting quasi-periodic behavior which Fourier models may struggle to model \citep[e.g.][]{McCarthy_2024, McCarthy_2025}. We therefore employ GPs to ensure a model-independent period determination in the event that our physical model and/or systematics model from Section \ref{subsubsec:model} introduces a systematic bias in measured periods.

Following the approach from \citet{McCarthy_2024}, we use {\tt\string celerite2} \citep{celerite1, celerite2} to fit models to each of our light curves. We use a {\tt\string RotationTerm} kernel as defined in the \texttt{celerite2} documentation, which uses a mixture of two stochastically driven damped simple harmonic oscillator kernels ($k_{\rm SHO}$), with one at the rotational period $P$ and one at the second-order harmonic, $P/2$:

\begin{equation}
\begin{split}
k(\tau) ={}& k_{\rm SHO}\left(\tau;\, S_1, Q_1, \omega_1\right) \\
         & + k_{\rm SHO}\left(\tau;\, S_2, Q_2, \omega_2\right),
\end{split}
\label{eq:rotation_kernel}
\end{equation}

\noindent where $k_{\rm SHO}$ is defined by Equation 23 in \citet{celerite1}. The {\tt\string RotationTerm} kernel contains five original parameters: $\sigma$, the standard deviation (amplitude) of the process, $P$, the rotational period, $Q_0$, the quality factor which controls the damping of the process, $dQ$, the difference in quality factors between the first and second modes, and $f$, the fractional amplitude of the second mode compared to the primary. These parameters relate the first and second modes by:

\begin{equation}
\begin{array}{ll}
Q_1 = \dfrac{1}{2} + Q_0 + dQ,
& Q_2 = \dfrac{1}{2} + Q_0, \\[10pt]
\omega_1 = \dfrac{4\pi Q_1}{P\sqrt{4Q_1^2-1}},
& \omega_2 = \dfrac{8\pi Q_1}{P\sqrt{4Q_1^2-1}}, \\[10pt]
S_1 = \dfrac{\sigma^2}{(1+f)\,\omega_1 Q_1},
& S_2 = \dfrac{f\,\sigma^2}{(1+f)\,\omega_2 Q_2}.
\end{array}
\end{equation}

\noindent We also include an additional vertical offset term, $\mu$, and a ``jitter'' term as recommended within the \texttt{celerite2} documentation to account for additional measurement uncertainty, making a total of seven parameters.

We determined the best-fitting parameters and uncertainties of the model with a Markov Chain Monte Carlo (MCMC) using the \texttt{emcee} package \citep{emcee}. The log-likelihood function is calculated using the built-in \texttt{log\_likelihood} function within \texttt{celerite2}, defined by Equation 3 in \citet{celerite1}. We set a uniform prior for the period between $1-16$ hr, also setting the $dQ$ parameter to a fixed value of 0.5 due to the sampler being unable to effectively constrain this parameter. We fit models on the original uncorrected light curves, using 64 chains with 10000 steps and discarding the first 500 as burn-in. We quote the 16th, 50th, and 84th percentiles of the posterior distribution as the best-fit values and uncertainties. We find the period posterior for some wavelength bins to exhibit bimodal peaks (see Figure \ref{fig:0.8-1.0_corner}, \ref{fig:1.6-1.8_corner}, and \ref{fig:1.8-2.0_corner}). In these cases, we split the posterior distribution at the local minimum between the two peaks of the posterior distribution, and then extract the values and uncertainties from the separate posteriors as our two measured periods. The best-fit models are shown in Figure \ref{fig:GP_fit} and the best-fit parameters are summarized in Table \ref{tab:GP}. In nearly all wavelength bins, we obtain a single best-fit period between $10-12$ hr, with the exception of the $0.8-1.0$ $\mu$m, $1.6-1.8$ $\mu$m, and $1.8-2.0$ $\mu$m bins. These bins additionally obtain periods of $6.94^{+1.37}_{-1.08}$ hr, $5.87^{+0.83}_{-0.61}$, and $5.56^{+0.43}_{-0.39}$, respectively, degenerate with a $\sim12$ hr period solution. This degeneracy in period solutions likely arises from the lower S/N within these wavelength bins and their double-peaked features, resulting in their light curves exhibiting peaks that are consistent in amplitude within uncertainties (see Figure \ref{fig:gp_bimodal}). Therefore, the model has more difficulty in distinguishing between a $\sim12$ hr and $\sim6$ hr period within these wavelength bins.

\subsection{Light Curve Clustering} \label{subsec:clustering}

\begin{figure*}[htb!]
    \centering
    \includegraphics[width=0.85\linewidth]{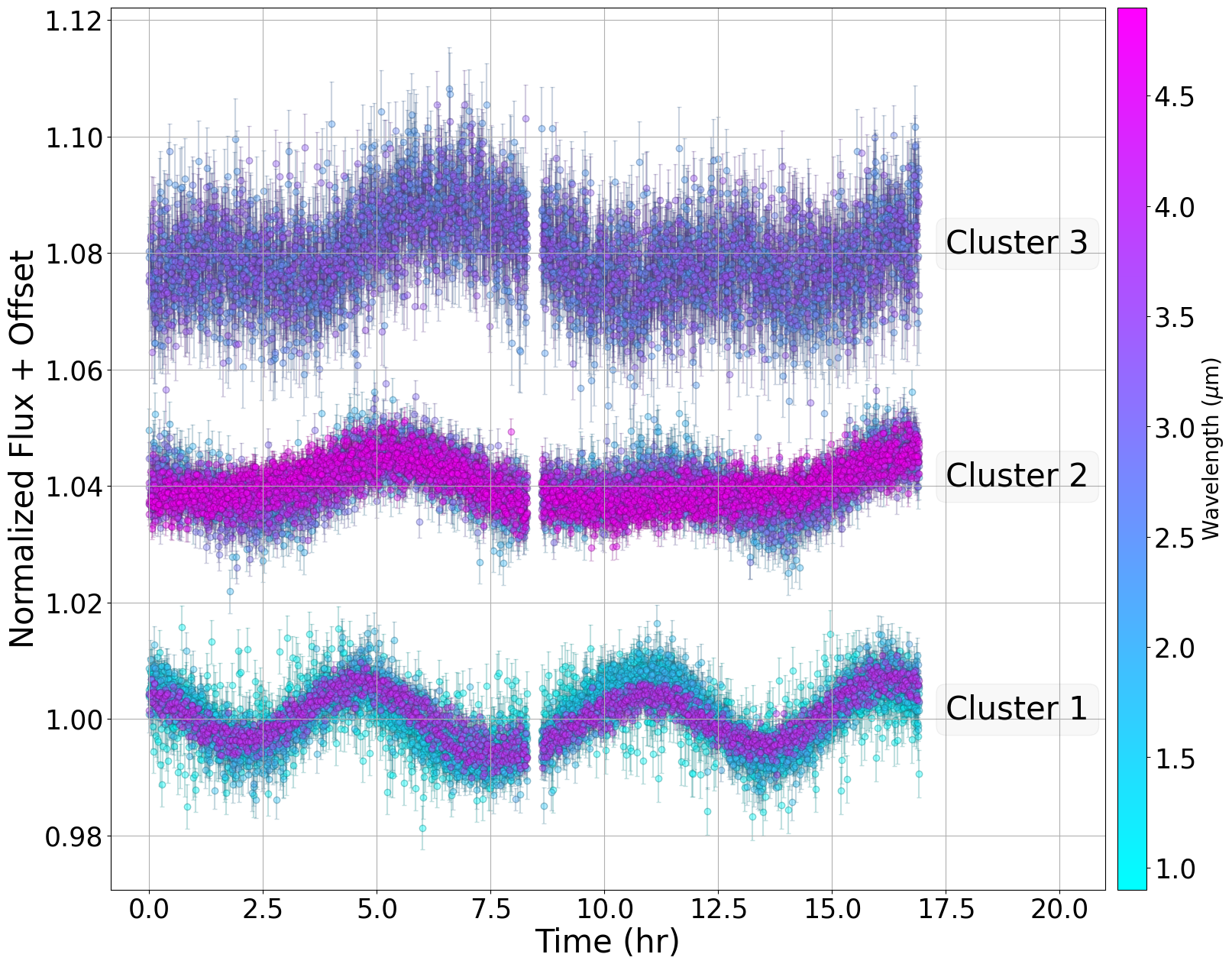}
    \caption{Clustered light curves assigned by the k-means clustering algorithm. Each light curve is colored according to its wavelength. Cluster 1 includes the bins within $0.8-1.8$ $\mu$m, $2.0-2.2$ $\mu$m, and $3.8-4.2$ $\mu$m, cluster 2 includes the bins within $1.8-2.0$ $\mu$m, $2.8-3.2$ $\mu$m, $3.6-3.8$ $\mu$m, and $4.2-5.0$ $\mu$m, and cluster 3 includes the bins within $2.2-2.8$ $\mu$m and $3.2-3.6$ $\mu$m.}
    \label{fig:clustering}
\end{figure*}

From our modeling and periodogram results, we find observable variability across all of the wavelength bins, with light curves showing wavelength-dependent behavior. Yet, from Figure \ref{fig:lc_stack}, light curves at certain wavelengths are observed to share similar features. To group together light curves of similar shape and determine the number of distinct light curve patterns, we employ the k-means clustering algorithm as implemented in \citet{Biller_2024} on the corrected light curves from Figure \ref{fig:fourier_fits}. Prior to clustering, we smooth the light curves using the {\tt\string scipy.signal.savgol\_filter} to account for the varying S/N across wavelength bins. This filter smooths the light curves by fitting subsets of points with a low-order polynomial within a sliding window. The central points of the fitted polynomial within the window then replace the original data points. This method produced improved results in clustering compared to binning the light curves in time, which still left significant differences in scatter across light curves. The smoothing method ensures that light curves are placed into clusters based only on their intrinsic shape, rather than S/N level. These smoothed light curves are input into the \texttt{KMeans} function from {\tt\string scikit-learn} \citep{scikit-learn}, which chooses initial cluster positions (centroids), assigns all light curves to the nearest centroid, recalculates the centroids as the mean of all assigned points, then repeats until the centroids stabilize. This is performed using a varying number of centroids ($\rm n_{clusters}$) from 1-11, calculating the sum of all the distances between individual cluster points and their respective centroids, also known as the sum of squared error (SSE), for each run. Using the elbow method via the {\tt\string KneeLocator} function from {\tt\string kneed} \citep{Satopaa_2011}, we determine the most appropriate value of $\rm n_{clusters}$ by finding where SSE no longer significantly decreases when adding an additional cluster. 

A plot of the clustering results is shown in Figure \ref{fig:clustering}, which shows the non-smoothed corrected light curves overplotted within their assigned clusters. We retrieve three distinct clusters that group all of the wavelength bins. Cluster 1 contains double-peaked light curves with a prominent $\sim6$ hr periodic feature, including the wavelength bins within $0.8-1.8$ $\mu$m, $2.0-2.2$ $\mu$m, and $3.8-4.2$ $\mu$m. Cluster 2 contains single-peaked light curves with a prominent $\sim12$ hr period, including bins within $1.8-2.0$ $\mu$m, $2.8-3.2$ $\mu$m, $3.6-3.8$ $\mu$m, and $4.2-5.0$ $\mu$m. Cluster 3 contains double-peaked light curves with a weakened peak near $\sim12.5$ hr, including bins within $2.2-2.8$ $\mu$m and $3.2-3.6$ $\mu$m. All of the clusters display peaks that are phase shifted relative to each other, with the most prominent phase shift appearing in cluster 3 relative to the other clusters. Within clusters, we find slight variations in shape across the light curves despite sharing overall similar variation patterns. From Figure \ref{fig:clustering}, we identify light curves within cluster 1 that showcase differing peak amplitudes, which are distinct between the shortest wavelength bins and the bins at $\sim4$ $\mu$m. Differences are also observed within cluster 2 light curves, where wavelength bins shorter than $\sim4$ $\mu$m exhibit a stronger peak and a following trough near $\sim11$ hr, while wavelength bins beyond $\sim4$ $\mu$m exhibit none of this behavior. These light curves only share the maximum peak feature located at $\sim5$ hr, which all share the same phase.

\subsection{Probed Atmospheric Pressure Levels} \label{subsec:contribution_function}

\begin{figure*}[htb!]
    \centering
    \includegraphics[width=0.85\linewidth]{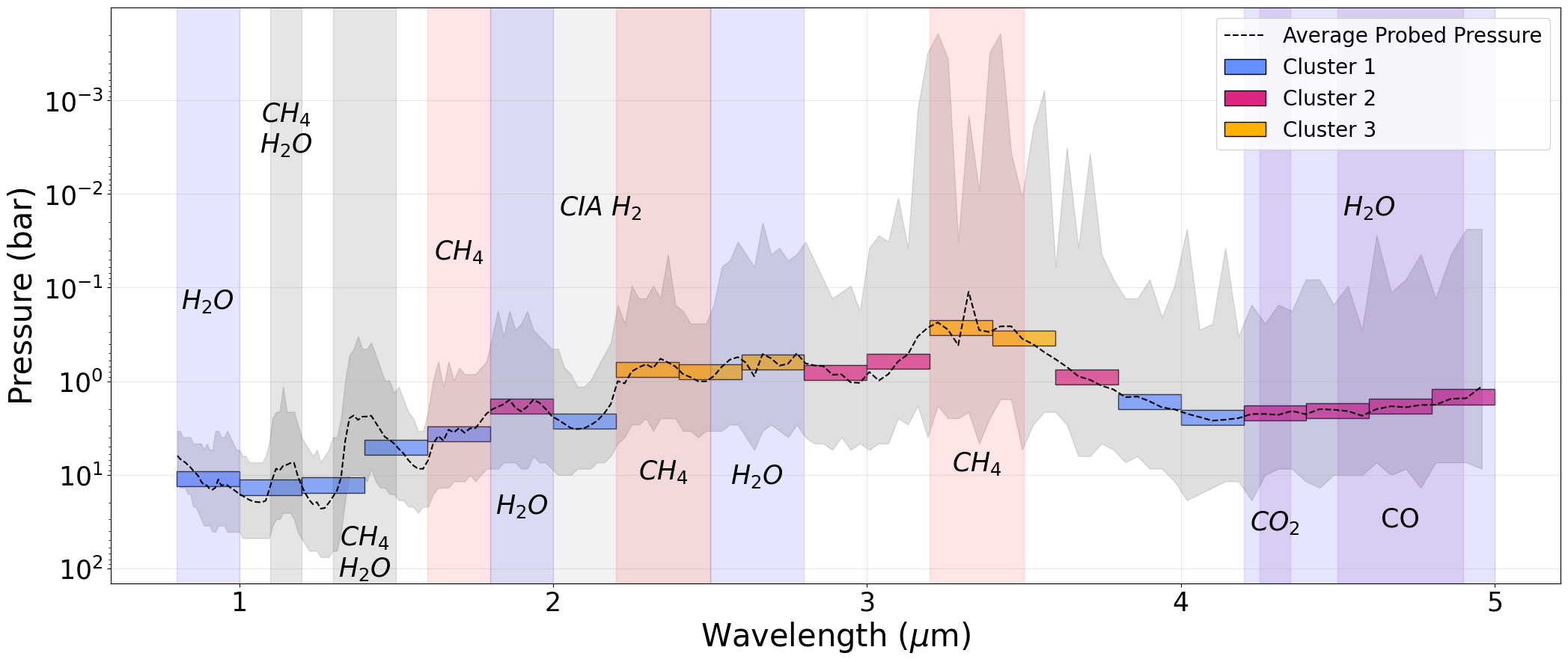}
    \caption{Contribution function from $0.8-5.0$ $\mu$m from a \texttt{Sonora Bobcat} model with $T_{\mathrm{eff}}=700$ K, $\log{g}=4.5$ (cgs), solar metallicity, and solar C/O. The average pressure probed is represented by the dashed line and the upper and lower limits of the characteristic pressures are highlighted in gray. The upper and lower limits are defined by the pressure range containing $\sim95\%$ of the emitted flux, which is computed following the methods in \citet{Phillippe_2026}. The assigned clusters of each wavelength bin are overlaid onto the average pressure probed in each region. Prominent absorption features are highlighted on the plot for reference.}
    \label{fig:cluster_pressure}
\end{figure*}

In this section, we aim to identify the pressure levels (depth) from which each light curve originates in the atmosphere. Pairing these identified pressures with the clustering results from Section \ref{subsec:clustering}, we can assign light curve clusters to specific pressure levels. To accomplish this, we use a contribution function, which quantifies the amount of flux emitted across pressure layers as a function of wavelength. We employ a contribution function (Figure \ref{fig:cluster_pressure}) from the grid produced by \citet{Phillippe_2026}, which uses the temperature-pressure profiles from the \texttt{Sonora Bobcat} models \citep{Marley_2021} and the \texttt{PICASO} package \citep{Mukherjee_2023}. We choose values of $T_{\mathrm{eff}}=700$ K and $\log{g}=4.5$ (cgs), motivated by results from prior modeling efforts \citep[e.g.][and references therein]{Meynardie_2025}. The generated model additionally assumes solar values for $\left[ \mathrm{M/H} \right]$ and C/O. While these chosen parameters may not precisely characterize the atmosphere of Ross 458c, we do not expect any fine-tuning of these parameters to broadly affect the general pressure trends in the generated contribution function. Therefore, we expect this approach to still be suitable for associating light curve behavior within general pressure regimes. 

The average pressure probed for each wavelength bin, along with its assigned cluster number, is shown in Figure \ref{fig:cluster_pressure}. Cluster 1 is shown to be probing the deepest pressure levels ($2-10$ bar), cluster 2 probes the intermediate depths of the atmosphere ($1-2$ bar), and cluster 3 probes the highest regions of the atmosphere ($0.1-1$ bar) relative to other light curves. While light curve behavior can be broadly assigned to distinct pressure levels, we find an overlap in probed pressures from clusters 1 and 2 within $3.8-5.0$ $\mu$m. We discuss the possible reasons for this pressure overlap in Section \ref{subsec:pressure_variability}.

\subsection{Wavelength-dependent Variability}

\begin{figure*}[htb!]
    \centering
    \includegraphics[width=0.85\textwidth]{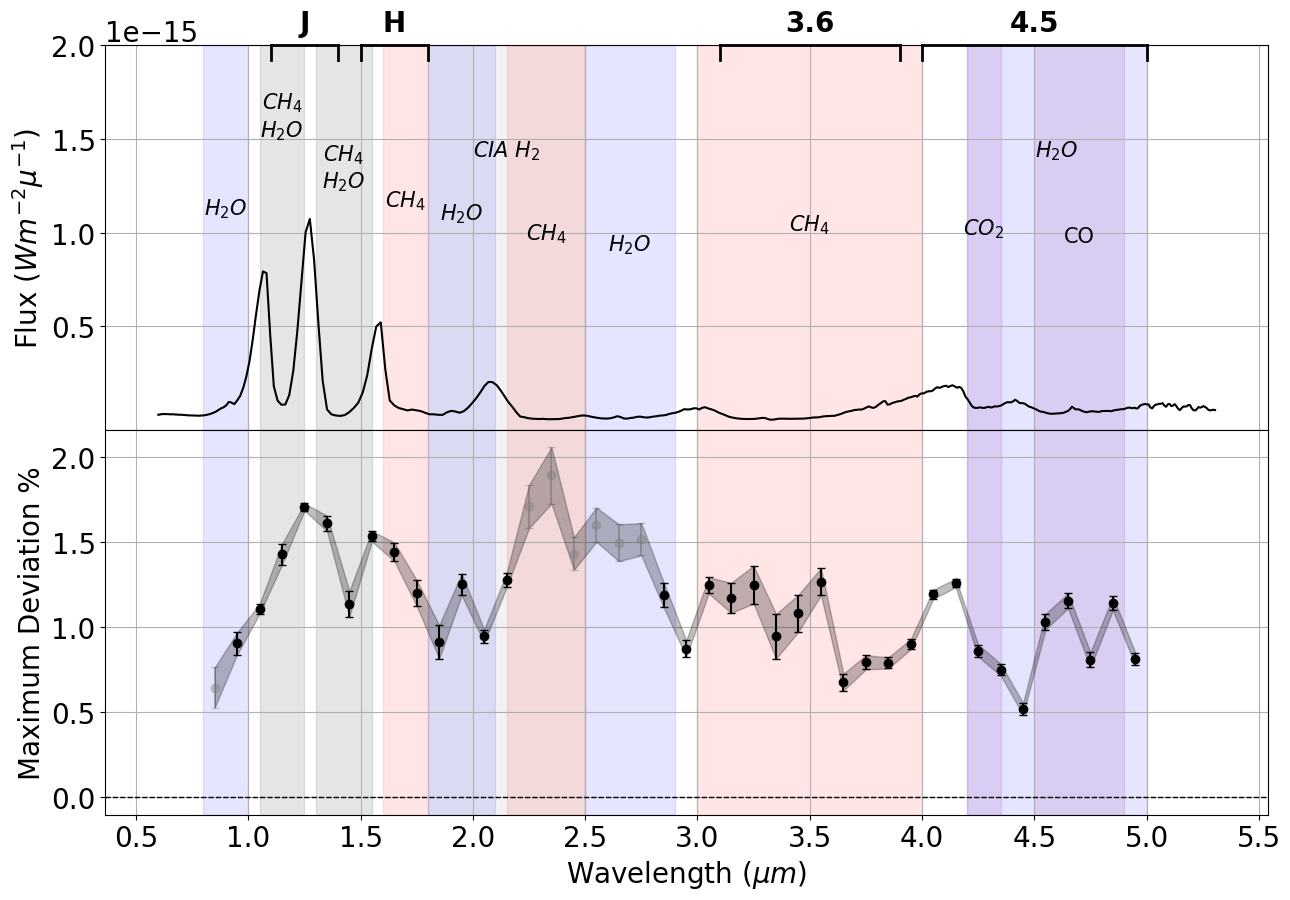}
    \caption{(Top) The time-averaged spectra of Ross 458c with highlighted absorption features. (Bottom) Maximum flux deviation as a function of wavelength for 0.1 $\mu$m binned light curves. We highlight regions with $\rm{S/N}<60$ as gray points (which includes the 0.85 $\mu$m and $2.0-3.0$ $\mu$m points), noting the measured amplitudes may be overestimated. Prominent absorption features are highlighted on the plot for reference.} \label{fig:spectra_fr}
\end{figure*}  

We measure the variability amplitude as a function of wavelength, which may provide insight into the dominant physical mechanisms present within the atmosphere. We calculate the maximum deviation of variability across wavelength bins, which is defined as the difference between the maximum and minimum flux values in a light curve, divided by the average flux value across each wavelength bin. For this analysis, we construct light curves using 0.1 $\mu$m-wide bins between $0.8-5.0$ $\mu$m using the same method as in Section \ref{subsec:lightcurves} that are binned for every 9 points, giving a cadence of $\sim10$ min. The light curves are also detrended using the same method as in Section \ref{subsubsec:model}. The maximum and minimum flux values are calculated by averaging the nearest 11 data points around the maximum and minimum peak values for each light curve, which adequately captures the extent of the maxima and minima of the light curves without capturing too many data points outside these extrema. We multiply the final maximum deviation values by 100 to obtain the variability amplitude percentages, shown in Figure \ref{fig:spectra_fr}. We found that including fewer data points in our calculations generally finds consistent amplitude values within measured uncertainties, while also increasing the measurement uncertainty. Adding more than 11 points typically gives decreased amplitude values, as the calculation begins to include points closer to the median flux value of each light curve, likely underestimating true amplitudes. For our final calculation, variability amplitudes range approximately from $0.5-1.9\%$. We identify peaks in variability amplitude of $1.71\pm0.02\%$ and $1.89\pm0.17\%$ at 1.25 $\mu$m and 2.35 $\mu$m, respectively. While the 2.35 $\mu$m point represents the highest measured amplitude, this wavelength bin and the surrounding region also possesses the lowest S/N ($\sim40$) within the whole spectrum, and we therefore apply caution when interpreting the obtained amplitude in the event that uncertainties are being underestimated. The lowest observed variability amplitudes are found at 0.85 $\mu$m and 4.45 $\mu$m, measured to be $0.65\pm0.12\%$ and $0.52\pm0.03\%$, respectively. Variability is also observed to be enhanced between $3.0-3.5$ $\mu$m, at 4.2 $\mu$m, and between $4.5-5.0$ $\mu$m. We examine the possible mechanisms that are responsible for this observed behavior in Section \ref{subsec:variability_mechanisms}.

\section{Discussion} \label{sec:discussion}

\subsection{Rotational Period of Ross 458c} \label{subsec:rotationalperiod}

In this section, we discuss the results for the rotational period obtained in Section \ref{subsec:period}. The Fourier model detects both periods of between $10-14$ hr and $5-6$ hr across all wavelength bins, with the exception of the $0.8-1.0$ $\mu$m bin. The GP model also detects a period of $\sim12$ hr within all wavelength bins, except for $0.8-1.0$ $\mu$m, $1.6-1.8$ $\mu$m, and $1.8-2.0$ $\mu$m, which find degenerate period solutions in their posteriors at both $\sim12$ hr and $\sim6$ hr. Our identified period of $\sim12$ hr supports the conclusions made in \citet{Manjavacas_2026}, which identify a rotational period of $11.57\pm0.09$ from Fourier model fits to the $1.1-1.63$ $\mu$m region. They demonstrate that the previously measured period of $6.75\pm1.58$ hr from \citep{Manjavacas_2019} likely instead represents the second-order harmonic.

The periodogram analysis also detects periods at either $\sim12$ hr or $\sim6$ hr, depending on the wavelength. Bins within $0.8-2.2$ $\mu$m and $3.8-4.2$ $\mu$m detect a $\sim6$ hr period, but have no detection or only weakly detect the $\sim12$ hr period. These light curves are associated with strong second-order harmonic (double-peaked) features. Within the $4.2-5.0$ $\mu$m bins, the $\sim12$ hr period is more strongly detected relative to the $\sim6$ hr period, with the $\sim6$ hr period notably going undetected in the $4.6-4.8$ $\mu$m bin. These light curves instead show a much stronger first-order harmonic feature. The remaining wavelength bins instead generally show first- and second-order harmonic features that are similar in amplitude. This is reflected in the resulting periodograms, which typically show similar periodogram peak strengths at both $\sim12$ hr and $\sim6$ hr. 

The inconsistent dominant period detections within the periodogram analysis highlight the potential limitations of this method, which is strongly model-dependent. For this analysis, the periodogram fits a first-order truncated Fourier series to produce the resulting period power spectrum, identifying the incorrect rotational period within wavelengths that exhibit strong second-order harmonic variations. While this may be remedied by incorporating more complex models within the periodogram, it would also likely be at the cost of adding additional spurious periodogram peaks \citep{VanderPlas_2018}. The $\sim12$ hr period is only identified by the periodogram largely in part due to the wide wavelength coverage of the dataset, which covers regions that display first-order brightness variations. Therefore, periodograms should be used with caution when analyzing data that is bandpass-limited, as they may only cover regions dominated by higher-order harmonic features. Solely relying on this method may result in a period determination that is underestimated. We find that methods that effectively compare fits of varying model complexity, such as in Section \ref{subsubsec:model}, instead provide more consistent period detection across all wavelength bins.

\begin{figure*}[p]
    \centering
    \includegraphics[width=\textwidth,height=\textheight,keepaspectratio]{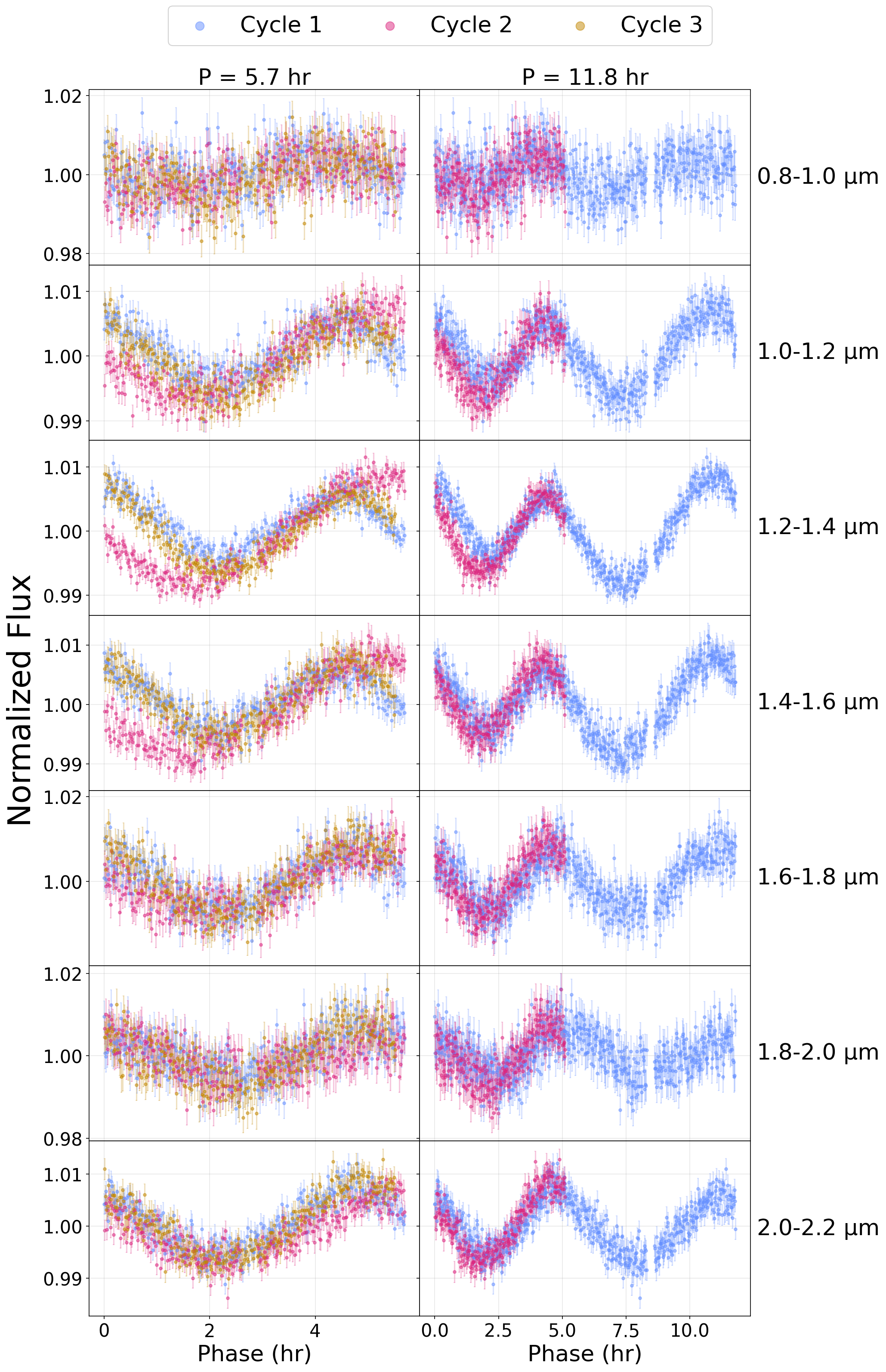}
    \caption{Phase folded light curves when applying both 5.7 hr (left) and 11.4 hr (right) as the rotational period for the 0.8-1.0~$\mu$m bin through the 2.0-2.2~$\mu$m bin. The data points are colored according to the ``rotation'' number within the observations.}
    \label{fig:phasefold1}
\end{figure*}

\begin{figure*}[p]
    \ContinuedFloat
    \centering
    \includegraphics[width=\textwidth,height=\textheight,keepaspectratio]{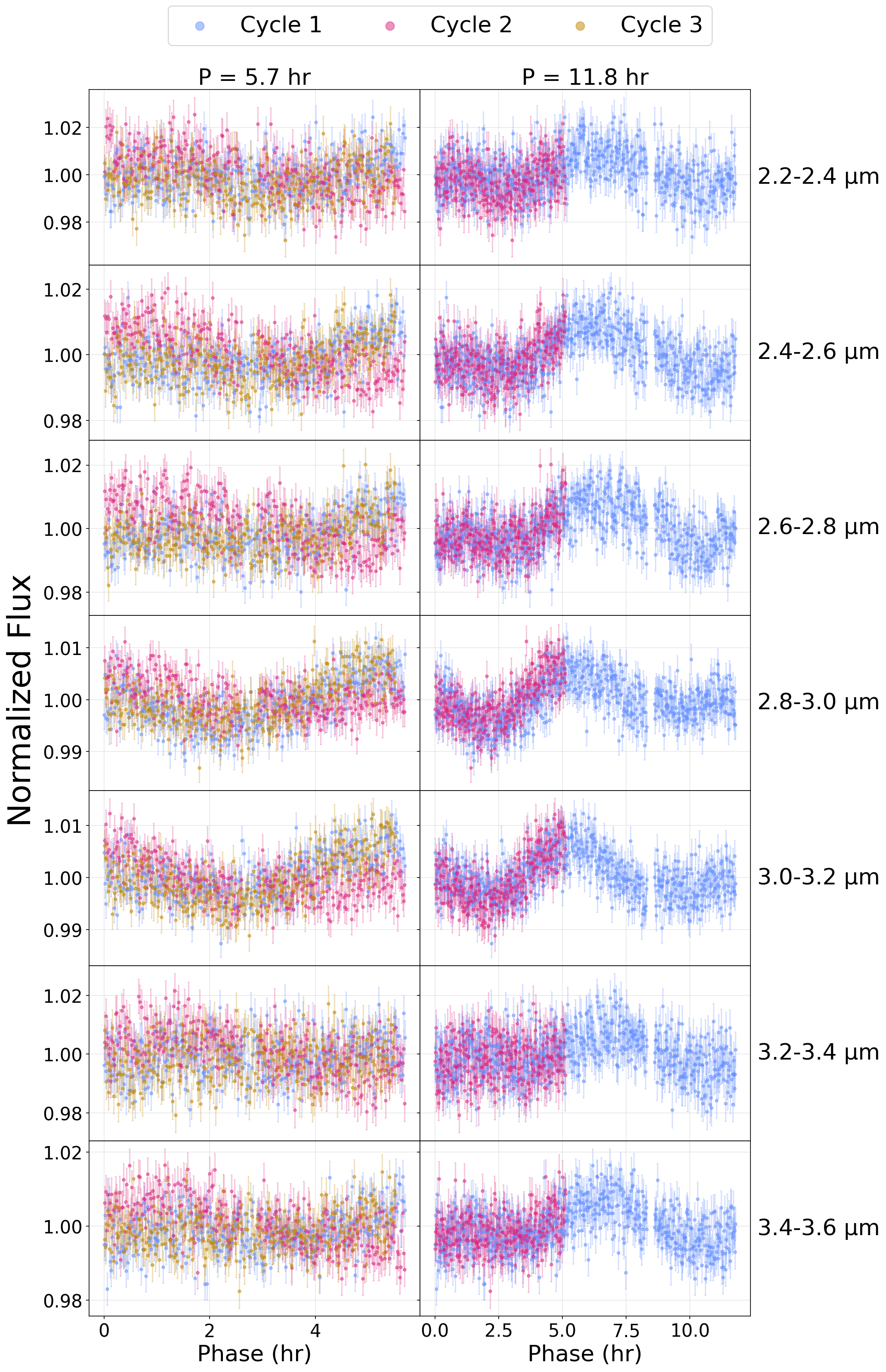}
    \caption{Phase folded light curves when applying both 5.7 hr (left) and 11.4 hr (right) as the rotational period for bins $2.2-2.4$ $\mu$m through $3.4-3.6$ $\mu$m.}
\end{figure*}

\begin{figure*}[p]
    \ContinuedFloat
    \centering
    \includegraphics[width=\textwidth,height=0.9\textheight,keepaspectratio]{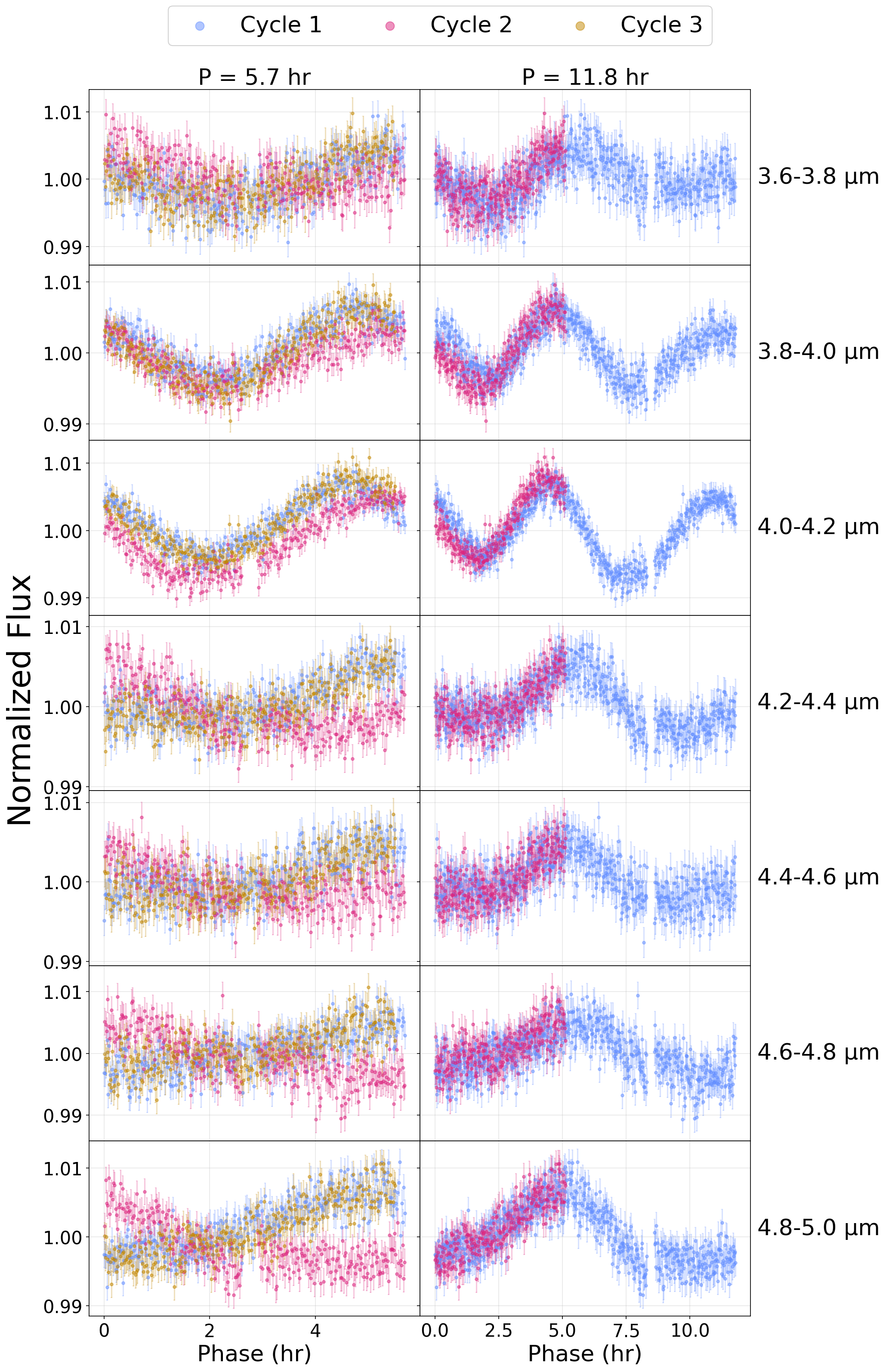}
    \caption{Phase folded light curves when applying both 5.7 hr (left) and 11.4 hr (right) as the rotational period for bins $3.6-3.8$ $\mu$m through $4.8-5.0$ $\mu$m.}
\end{figure*}

To test the period values obtained across our methods, we first phase fold the light curves using chosen values of 5.7 hr and 11.4 hr as shown in Figure \ref{fig:phasefold1}, acting as estimates for the first- and second-order harmonics. Folded light curves using the true rotational period are expected to consistently overlap across cycles. The 5.7 hr folded light curves (left panels in Figure \ref{fig:phasefold1}) do not consistently overlap across cycle 1 and cycle 2, even within wavelength bins where the second-order harmonic feature dominates (e.g., bins within $1.0-2.2$ $\mu$m). Cycle 3 instead shows more consistent overlap with cycle 1. The 11.4 hr folded light curves (right panels in Figure \ref{fig:phasefold1}) instead show consistent overlap across consecutive cycles within all of the wavelength bins. This improvement is evident despite the observations not covering a complete second rotation. The $1.2-1.4$ $\mu$m bin notably shows a discrepancy between cycles at the minimum near 2.5 hr, which is not observed in other bins. This may be due to differences in the flux calibration across the observation visits or due to physical light curve evolution across rotations. Despite this, the overall overlap is still significantly improved compared to the 5.7 hr folded light curves.  

We therefore estimate the rotational period by taking the median and standard deviation of our measured periods from the GP fits in Section \ref{subsubsec:GPs}, as this method produced a detection of the $\sim12$ hr period across all wavelength bins. Excluding the shorter periods obtained from wavelength bins which show degenerate period solutions, we obtain a final period of $11.20\pm0.59$ hr, consistent with the period obtained by \citet{Manjavacas_2026}. Longer observational baselines may help further constrain this rotational period, as our observations cover less than two full rotational periods under this assumption. \citet{Manjavacas_2019} only detected a period consistent with the second-order harmonic, lacking any detection of the longer periodic component. This non-detection was likely driven by a combination of the strong double-peaked feature of the light curve, a shorter observational baseline, and lower S/N of their observations.

Similar wavelength-dependent double-peaked light curve behavior, which exhibits second-order harmonic variations at specific wavelengths, has also been identified in previous JWST monitoring campaigns, suggesting this behavior may be common in variable brown dwarfs and planetary-mass objects. \citet{Biller_2024} observed double-peaked light curves in WISE 1049B at $<2.3$ $\mu$m and $>8.5$ $\mu$m. \citet{McCarthy_2025} observed double trough and double-peaked features at $<2.1$ $\mu$m and $4.2-8.5$ $\mu$m, respectively. The exact mechanism(s) that drive this behavior have not been identified, yet the presence of two separate features in opposite hemispheres has been offered as a physical explanation \citep[e.g.][]{OToole_2026}. The planetary-scale wave model presented in \citet{Apai_2017}, in which atmospheric circulation generates banded structures of varying brightness, also models double-peaked light curves. Such behavior is predicted for cases where a single band possesses a second-order harmonic mode of brightness variations, or when two bands with first-order harmonic mode variations are approximately 90\degree~out of phase. Regardless of the true source of these harmonics, it is evident that second-order harmonics must be accounted for when attempting to model light curves.

We additionally detect a period of $\sim3.8$ hr for bins within $0.8-2.2$ $\mu$m, $3.8-4.2$ $\mu$m, and $4.6-4.8$ $\mu$m from both our Fourier model fits and periodogram analysis, which aligns closely to the third-order harmonic of the $\sim12$ hr period. While statistically significant, this period is never observed to be the dominant period within any wavelength bins, and is always found as a weaker component to the detected $\sim12$ hr and/or $\sim6$ hr periods. This is clearly demonstrated within the periodograms in Figure \ref{fig:LS_overplot} and \ref{fig:MCLS_grid}, where the periodogram power of the $\sim3.8$ hr detection is significantly weaker relative to other period detections. The consistency of the third-harmonic detection across these two methods may arise due to the similarity in their model assumptions, which both employ truncated Fourier series. For the Fourier model, additional terms have periods which are fixed to harmonic values, and adding additional terms can provide an improved fit even if the additional harmonic periods are not necessarily astrophysical. Fitting the light curves with a planetary-scale wave model, in which period terms are unconstrained, would determine whether the detection of this harmonic is robust to model selection. In the event that these third-order harmonic detections are astrophysical, it is likely they are being driven by similar underlying mechanisms which drive observed second-order harmonic variations within brown dwarf light curves.

\subsection{Pressure-dependent Variability} \label{subsec:pressure_variability}

From Figure \ref{fig:clustering} and the clustering analysis in Section \ref{subsec:clustering}, we identify distinct light curve shapes across the spectrum. Light curves that are similar in shape are likely being driven by similar mechanisms, suggesting that light curves that significantly deviate from one another also likely have significant differences in their underlying mechanisms \citep[][]{Biller_2024, McCarthy_2025, Chen_2025, Oliveros-Gomez_2026}. From the contribution function in Figure \ref{fig:cluster_pressure}, we associate light curve clusters with broadly distinct pressure levels in the atmosphere of Ross 458c. This pressure-dependent behavior may be interpreted as vertical inhomogeneity within the atmosphere, either due to differences in variability mechanisms or changes in structure, such as varying cloud shape, across pressure levels. 

The $3.8-5.0$ $\mu$m region presents itself as a discrepancy for this analysis, as the $3.8-4.2$ $\mu$m light curves and $4.2-5.0$ $\mu$m light curves supposedly probe similar pressure levels while representing two different light curve clusters (clusters 1 and 2, respectively) based on the contribution function. However, we note that the \texttt{Sonora Bobcat} models incorporate rainout chemical equilibrium and are cloud-free, yet disequilibrium chemistry has been suggested to be significant in late-T dwarf atmospheres \citep[e.g.][]{Miles_2020, Lueber_2026, Kothari_2026}, and recent studies find evidence for the presence of sulfide condensates in Ross 458c \citep[][Zhang et al.~submitted]{Meynardie_2025}. Therefore, we can likely attribute the discrepancy in cluster behavior to the incorrect assumptions made for the generated contribution function, highlighting the need for models which incorporate both clouds and disequilibrium chemistry at lower temperatures. Zhang et al.~(under review) produces a contribution function from a free chemistry atmospheric retrieval to the time-averaged NIRSpec/PRISM data, also including the effects of clouds. A reanalysis of cluster/pressure behavior incorporating these effects may provide additional insight into the observed light curve behavior.

\subsection{Potential Variability Mechanisms} \label{subsec:variability_mechanisms}

We compare our variability amplitude trends with the predictions outlined in \citet{Morley_2014}, which explore models for both cloud- and hot spot-driven variability and act as a guide for interpreting the observed variability. From Figure 1 of \citet{Morley_2014}, variability driven by patchy clouds will display the greatest amplitudes within opacity windows in the $Y$-, $J$-, and $H$-bands ($<2~\mu\rm m$) that probe the deepest layers of the atmosphere. Minimal variability is expected between $\sim2-4$ $\mu$m, which probe the upper layers of the atmosphere, with lower-amplitude variability also predicted between $\sim4-5$ $\mu$m. In contrast, Figure 4 of \citet{Morley_2014} predicts that variability driven by hot spots produces the strongest variability in higher-opacity regions ($\sim2-4$ $\mu$m). High-altitude heating more strongly enhances flux in tightly constrained regions within this wavelength range that probe the absolute highest layers of the atmosphere, leading to more drastic variability amplitudes. Deeper heating in the atmosphere instead more weakly and uniformly enhances the flux across this wavelength range, resulting in lower and more uniform variability amplitudes between $\sim2-4$ $\mu$m. Limited variability is instead expected at wavelengths within opacity windows, particularly in the $Y$-, $J$-, and $H$-bands, along with the $\sim4-5$ $\mu$m region. 

From Figure \ref{fig:spectra_fr}, we see trends that are consistent with the presence of both mechanisms simultaneously, with enhanced variability amplitudes observed across most wavelengths. We detect peaks in variability amplitude within the $J$-band and the strong absorption feature within $\sim2-3$ $\mu$m, consistent with a cloud and hot spot scenario, respectively. While we remain cautious about the measured variability amplitudes within the $\sim2-3$ $\mu$m region due to its low S/N, we also detect enhanced variability within the higher S/N $\sim3.0-3.5$ $\mu$m region, similarly consistent with a hot spot scenario. Zhang et al.~(under review) finds that a combination of inhomogeneous $\rm Na_2S$ and $\rm KCl$ clouds and hot spots are necessary to produce the observed behavior from a joint fit of the time-averaged spectra and variability amplitude values from Figure \ref{fig:spectra_fr}. They identify a hot spot column within the atmosphere that is up to $\sim100$ K warmer between $3\times10^{-3}$ bar to 0.3 bar, indicative of energy injection within parts of the upper atmosphere. Auroral energy injection has been proposed as a potential mechanism for generating hot spots \citep{Hallinan_2015, Wandia_2026}. While Ross 458c currently has no confirmed detection of radio emission, late-T dwarfs are shown to be capable of producing radio emission and supporting conditions for auroral activity \citep{Route_2016, Kao_2018, Rose_2023, Wandia_2026}. More recently, \citet{Zuckerman_2026} find current models for auroral energy injection fail to reproduce observed thermal inversions within brown dwarfs, instead proposing alternate mechanisms such as Joule heating \citep{Smith_2026} or gravity waves \citep{Bougher_2005} as potential methods for heating within the upper atmosphere. \citet{Tan_Showman_2021a, Tan_Showman_2021b} show that radiative feedback from clouds can generate heating within the atmosphere due to greenhouse warming from cloud opacity, which may be plausible within Ross 458c due to the presence of $\rm Na_2S$ and $\rm KCl$ clouds. Future observations and work will be necessary to further constrain the properties and underlying mechanisms of the observed hot spots within Ross 458c.

Additionally, enhanced variability is observed within the CO feature at $\sim4.5-5.0$ $\mu$m, with comparable amplitudes as observed in the $J$-band. This is an unexpected result for either a patchy cloud or hot spot scenario, as patchy cloud variability is only expected to produce lower-amplitude variability within this region relative to the $\sim1-2$ $\mu$m region. This may suggest an additional mechanism that could be driving this behavior, which may also explain the variation in light curve shape beyond $\sim4$ $\mu$m in cluster 2 light curves observed in Figure \ref{fig:clustering}. Multi-epoch monitoring campaigns with JWST on WISE 1049AB have also revealed enhanced variability within a similar wavelength regime on the A-component \citep[][]{Biller_2024, Chen_2025, Oliveros-Gomez_2026}, with \citet{Oliveros-Gomez_2026} attributing this behavior to thermochemical instabilities \citep[][]{Tremblin_2016, Tremblin_2020}. This process is predicted to be driven by atmospheric dynamics that transport heat and alter the chemical equilibrium of the ongoing CO/CH$_4$ chemical reactions within a localized region, thus affecting observed variability within CO and CH$_4$ bands. Such a mechanism may be responsible for the enhanced variability amplitudes beyond $\sim4.5$ $\mu$m. The strong CO absorption feature in the Ross 458c spectra in Figure \ref{fig:spectra} suggests the presence of disequilibrium chemistry, which may also be tied to the process of thermochemical instabilities.

While we cannot obtain a complete picture of the complex atmospheric processes only from visual inspection of the maximum flux deviation, it is evident that multiple mechanisms are necessary to explain the observed light curve behavior. Future work that employs custom variability models that explore clouds, spots, aurora, and disequilibrium chemistry as mechanisms of variability will likely provide more insight into the atmospheric processes within Ross 458c.

\section{Conclusion} \label{sec:conclusion}

In this paper, we report the results of time-series monitoring of Ross 458c using NIRSpec BOTS PRISM from Cycle 3 program GO 5226, covering a total of 16.6 hr of observations. This is the first monitoring campaign conducted with JWST for a late-T dwarf with simultaneous coverage from $0.6-5.3$ $\mu$m. Such coverage allows for robust characterization of the variability within Ross 458c across a wide range of wavelengths, allowing us to constrain the variability mechanisms that are driving this observed variability.

\begin{enumerate}
    \item We constructed light curves in 0.2 $\mu$m bins from $0.8-5.0$ $\mu$m, revealing that Ross 458c is variable across all wavelengths. We also find wavelength-dependent behavior of the variability, noting different harmonics and phase shifts between light curves.
    \item We measured the periodicities present within the constructed light curves, using both modeling and periodogram analysis. We detect periods of $\sim12$ hr and $\sim6$ hr across all light curves, with the $\sim6$ hr period consistent with the period obtained in \citet{Manjavacas_2019} and the $\sim12$ hr period consistent with the findings in \citet{Manjavacas_2026}. Given that the $\sim12$ hr value is the longest period identified across multiple methods and produces consistent overlap from phase folding, we conclude that this is the true rotational period of Ross 458c. We highlight the potential limitations of the periodogram analysis, which struggled to consistently identify the $\sim12$ hr period across all wavelength bins. From our results, we estimate a final rotational period of $11.20\pm0.59$ hr. Longer baselines will be necessary for improving the constraint on this period.
    \item We performed k-means clustering on the light curves to identify distinct variability behavior across wavelength bins. We identify 3 distinct clusters of light curves, with the most prominent feature differentiating these clusters being the relative phase shift between light curves. We identify the average pressures probed by each wavelength bin from a generated contribution function using \texttt{Sonora Bobcat} models and \texttt{PICASO} for $T_{\mathrm{eff}}=700~\rm K$ and $\log{g}=4.5$. The three clusters probe three atmospheric pressure regimes, with cluster 1 probing the deepest layers ($2-10$ bar), cluster 2 probing the intermediate layers ($1-2$ bar), and cluster 3 probing the highest layers of the atmosphere ($0.1-1$ bar). We find overlapping pressures for clusters 1 and 2 beyond $\sim4$ $\mu$m, likely due to the incorrect physical assumptions made when generating our contribution function. Reapplying this analysis with a contribution function which incorporates additional atmospheric effects such as disequilibrium chemistry and clouds will likely help provide more insight into this observed behavior.
    \item We measure the maximum deviation of variability across the entire spectrum, comparing with the predictions outlined in \citet{Morley_2014} to identify the mechanisms driving the observed variability. We find that clouds or hot spots alone are not sufficient for explaining the observed behavior and that both mechanisms are likely present simultaneously. We also identify enhanced variability at $>4.5$ $\mu$m, which may be evidence for an additional mechanism. A more sophisticated modeling analysis will be necessary to understand the dynamics within the atmosphere of Ross 458c and other late-T brown dwarfs.
\end{enumerate}

\begin{acknowledgments}

This work is based on observations made with the NASA/ESA/CSA James Webb Space Telescope. The data were obtained from the Mikulski Archive for Space Telescopes at the Space Telescope Science Institute, which is operated by the Association of Universities for Research in Astronomy, Inc., under NASA contract NAS 5-03127 for JWST. These observations are associated with program GO~5226.

Support for program GO~5226 was provided by NASA through a grant from the Space Telescope Science Institute, which is operated by the Association of Universities for Research in Astronomy, Inc., under NASA contract NAS 5-03127.

The JWST data presented in this article were obtained from the Mikulski Archive for Space Telescopes (MAST) at the Space Telescope Science Institute. The specific observations analyzed can be accessed via \dataset[DOI: 10.17909/7d5f-ex98]{https://doi.org/10.17909/7d5f-ex98}

Paulo Miles-Pa\'ez acknowledges the use of the grant RYC2021-031173-I funded by MCIN/AEI/10.13039/501100011033 and by the “European Union NextGenerationEU/PRTR” as well as project PID2022-137241NB-C42 funded by the Spanish “Ministerio de Ciencia, Innovaci\'on y Universidades”.

This work is partly based on data from the EMIR instrument, the near-infrared camera and spectrograph mounted on the Gran Telescopio Canarias.

\end{acknowledgments}




%

\facilities{James Webb Space Telescope/NIRSpec}


\software{\texttt{scipy} \citep{scipy}, \texttt{dynesty} \citep{Speagle_2020}, \texttt{astropy} \citep{astropy_2013, astropy_2018, astropy_2022}, \texttt{celerite2} \citep{celerite1, celerite2}, \texttt{emcee} \citep{emcee}, \texttt{scikit-learn} \citep{scikit-learn}, \texttt{kneed} \citep{Satopaa_2011}, \texttt{PICASO} \citep{Mukherjee_2023}, \texttt{numpy} \citep{numpy}, \texttt{matplotlib} \citep{matplotlib}}


\appendix

\section{Light Curve Systematics Correction}
\label{appendix:systematics}

\setcounter{figure}{0}
\setcounter{table}{0}

\renewcommand{\thefigure}{A\arabic{figure}}
\renewcommand{\thetable}{A\arabic{table}}

\begin{figure*}[htb!]
\centering
\includegraphics[width=0.8\textwidth]{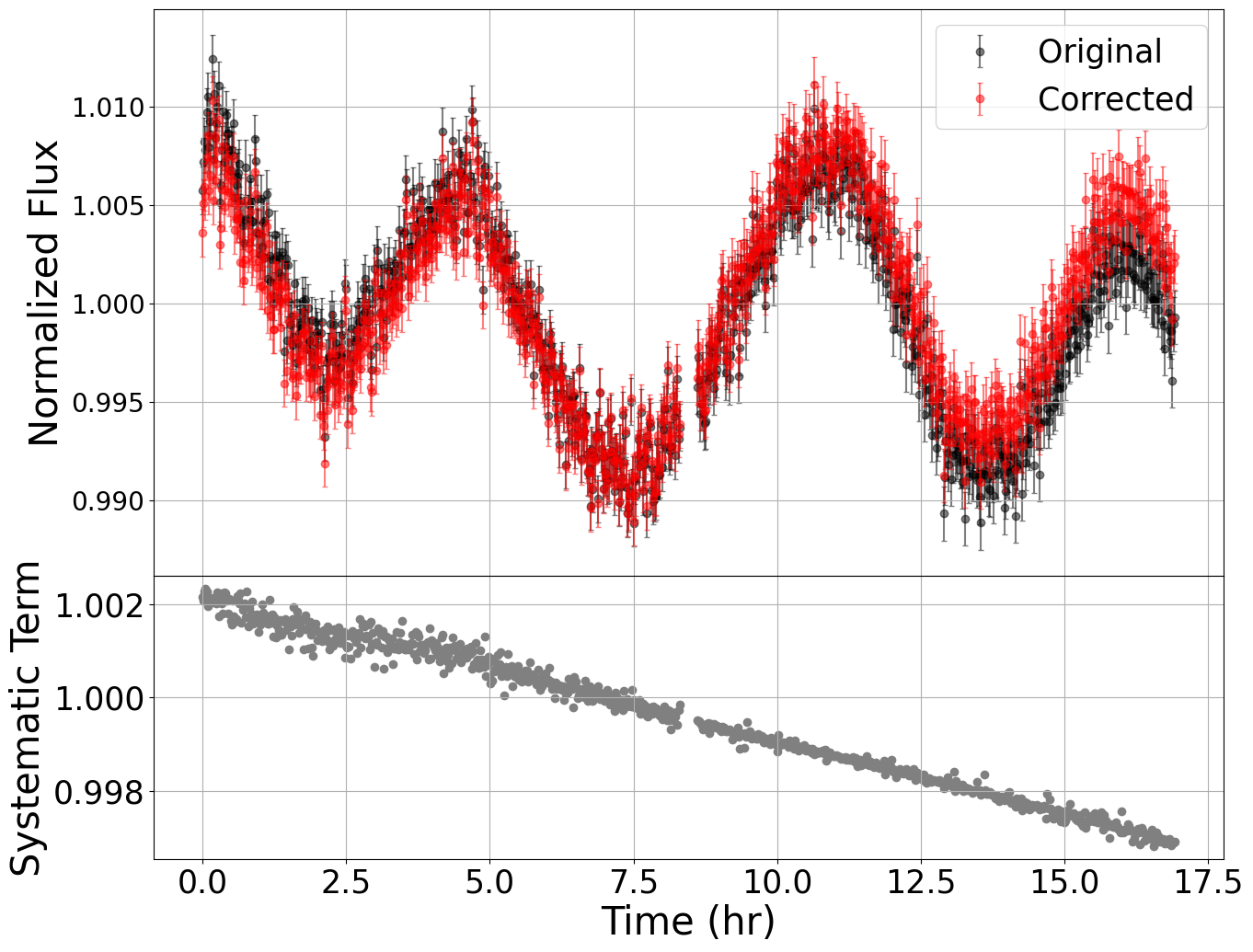}
\caption{Example trend-corrected light curve of the $1.2-1.4$ $\mu$m bin. The top figure shows a comparison between the original data (black) and the corrected data with the systematics term divided out (red). The bottom figure shows the systematics term as a function of time with the best-fit parameters from the nested sampling analysis.} \label{fig:lc_correc}
\end{figure*}

\begin{deluxetable*}{rccccc}
\tabletypesize{\footnotesize}
\tablewidth{0pt}
\tablecaption{Nested sampling results of the best-fit systematics model for each wavelength bin. The quoted values for each parameter are derived from the 50th percentile value from the posterior distribution, and the quoted uncertainties are derived from the 16th and 84th percentiles. \label{tab:systematics}}
\tablehead{
\colhead{Bin ($\mu$m)} & \colhead{$p_0$} & \colhead{$p_1$ $(\times 10^{-2})$} & \colhead{$p_2$ $(\times 10^{-2})$} & \colhead{$p_3$} & \colhead{$p_4$ $(\times 10^{-4})$}
}
\startdata
0.8-1.0 & $1.0013_{-0.0003}^{+0.0003}$ & $4.07_{-2.84}^{+2.78}$ & $-3.32_{-4.53}^{+4.61}$ & $-8.60_{-5.64}^{+5.48}$ & $-1.58_{-0.24}^{+0.25}$ \\
1.0-1.2 & $1.0020_{-0.0002}^{+0.0002}$ & $1.54_{-1.32}^{+1.33}$ & $1.06_{-2.27}^{+2.36}$ & $-3.53_{-2.54}^{+2.58}$ & $-2.63_{-0.12}^{+0.12}$ \\
1.2-1.4 & $1.0019_{-0.0001}^{+0.0001}$ & $2.08_{-0.98}^{+1.00}$ & $-1.59_{-1.87}^{+1.92}$ & $-5.24_{-1.86}^{+1.82}$ & $-3.07_{-0.08}^{+0.08}$ \\
1.4-1.6 & $1.0010_{-0.0002}^{+0.0002}$ & $3.11_{-1.54}^{+1.50}$ & $11.65_{-3.80}^{+3.94}$ & $-4.77_{-2.83}^{+2.82}$ & $-2.33_{-0.13}^{+0.13}$ \\
1.6-1.8 & $1.0008_{-0.0003}^{+0.0003}$ & $-2.63_{-2.31}^{+2.32}$ & $21.15_{-5.00}^{+4.94}$ & $-3.02_{-4.61}^{+4.64}$ & $-2.37_{-0.21}^{+0.21}$ \\
1.8-2.0 & $0.9987_{-0.0003}^{+0.0003}$ & $0.38_{-2.80}^{+2.82}$ & $1.82_{-6.12}^{+5.80}$ & $-0.53_{-5.41}^{+5.58}$ & $1.33_{-0.24}^{+0.25}$ \\
2.0-2.2 & $1.0001_{-0.0002}^{+0.0002}$ & $0.67_{-1.48}^{+1.47}$ & $11.24_{-2.83}^{+2.85}$ & $-3.66_{-2.86}^{+2.87}$ & $-0.80_{-0.13}^{+0.12}$ \\
2.2-2.4 & $0.9992_{-0.0006}^{+0.0006}$ & $-2.80_{-5.37}^{+5.20}$ & $-32.76_{-16.04}^{+15.21}$ & $0.69_{-10.37}^{+10.70}$ & $2.15_{-0.47}^{+0.46}$ \\
2.4-2.6 & $0.9980_{-0.0004}^{+0.0004}$ & $-1.64_{-3.60}^{+3.65}$ & $1.03_{-8.13}^{+7.88}$ & $5.82_{-7.31}^{+7.15}$ & $3.30_{-0.32}^{+0.31}$ \\
2.6-2.8 & $0.9980_{-0.0005}^{+0.0005}$ & $2.07_{-3.70}^{+3.64}$ & $-6.08_{-8.29}^{+8.14}$ & $-11.24_{-7.09}^{+7.46}$ & $3.90_{-0.33}^{+0.33}$ \\
2.8-3.0 & $0.9980_{-0.0003}^{+0.0003}$ & $0.52_{-2.05}^{+2.05}$ & $11.51_{-4.26}^{+4.18}$ & $-4.05_{-4.10}^{+4.17}$ & $2.58_{-0.18}^{+0.18}$ \\
3.0-3.2 & $0.9983_{-0.0003}^{+0.0003}$ & $-5.84_{-2.11}^{+2.15}$ & $0.46_{-5.31}^{+5.17}$ & $4.20_{-4.26}^{+4.24}$ & $2.22_{-0.19}^{+0.19}$ \\
3.2-3.4 & $0.9980_{-0.0005}^{+0.0005}$ & $-5.86_{-4.42}^{+4.44}$ & $-7.68_{-12.42}^{+11.36}$ & $17.21_{-8.70}^{+8.32}$ & $3.08_{-0.39}^{+0.40}$ \\
3.4-3.6 & $0.9983_{-0.0004}^{+0.0004}$ & $-4.74_{-3.37}^{+3.35}$ & $5.99_{-7.51}^{+7.16}$ & $11.55_{-6.66}^{+6.66}$ & $2.74_{-0.29}^{+0.29}$ \\
3.6-3.8 & $0.9988_{-0.0002}^{+0.0002}$ & $2.64_{-1.63}^{+1.64}$ & $7.90_{-3.61}^{+3.50}$ & $-0.77_{-3.28}^{+3.22}$ & $1.78_{-0.15}^{+0.14}$ \\
3.8-4.0 & $0.9999_{-0.0001}^{+0.0001}$ & $5.70_{-1.14}^{+1.15}$ & $3.45_{-2.17}^{+2.28}$ & $-1.17_{-2.24}^{+2.24}$ & $0.13_{-0.10}^{+0.10}$ \\
4.0-4.2 & $0.9997_{-0.0001}^{+0.0001}$ & $-2.18_{-0.94}^{+0.93}$ & $19.18_{-1.78}^{+1.77}$ & $4.70_{-1.91}^{+1.84}$ & $-0.61_{-0.08}^{+0.08}$ \\
4.2-4.4 & $0.9982_{-0.0002}^{+0.0002}$ & $-1.85_{-1.28}^{+1.27}$ & $-0.49_{-3.12}^{+2.98}$ & $-0.61_{-2.59}^{+2.56}$ & $2.14_{-0.11}^{+0.12}$ \\
4.4-4.6 & $0.9983_{-0.0002}^{+0.0002}$ & $-5.92_{-1.47}^{+1.42}$ & $2.08_{-3.13}^{+3.03}$ & $-1.62_{-2.89}^{+2.82}$ & $1.73_{-0.13}^{+0.13}$ \\
4.6-4.8 & $0.9977_{-0.0002}^{+0.0002}$ & $3.75_{-1.61}^{+1.63}$ & $3.23_{-4.29}^{+4.01}$ & $-7.17_{-3.22}^{+3.25}$ & $2.75_{-0.14}^{+0.15}$ \\
4.8-5.0 & $0.9967_{-0.0002}^{+0.0002}$ & $3.73_{-1.43}^{+1.44}$ & $7.78_{-2.81}^{+2.78}$ & $6.64_{-2.86}^{+2.81}$ & $3.99_{-0.13}^{+0.13}$ \\
\enddata
\end{deluxetable*}

Within our Fourier modeling analysis, we aim to analyze the influence of pointing drift using a systematics model employed in previous works \citep[e.g.][]{Rustamkulov_2022, Rustamkulov_2023, Alam_2025, Teske_2025} on the observed light curves. Alongside our physical model, we simultaneously fit a systematics model to the light curves that accounts for drift in the x- and y-direction on the detector, along with a linear trend with a time dependence. Figure \ref{fig:lc_correc} shows an example of the correction applied to a light curve from the best-fit model, and Table \ref{tab:systematics} shows the best-fit correction parameters for each light curve.

We find from the results that pointing drift does not strongly influence the observed spectroscopic variations. From Figure \ref{fig:lc_correc}, we observe the most significant effect to be the linear trend in the data, which displays a wavelength dependence. Similar trends have been observed in NIRSpec transit light curve data \citep[again, e.g.][]{Rustamkulov_2022, Rustamkulov_2023, Alam_2025, Teske_2025}. In the case that these trends represent physical variations in the atmosphere with long-term baselines, our limited observation time would make it difficult to properly characterize and analyze this behavior. Additionally, they are not expected to meaningfully influence the results of our rotational period measurements, as observed in the GP modeling in Section \ref{subsubsec:GPs}, which fit the uncorrected data and recovered similar periodicities to other methods which were applied on corrected data. We do not expect these trends to be of astrophysical origin, given similar observed systematic behavior of the NIRSpec instrument across studies. Regardless, a linear term is found to be a necessary component of brown dwarf light curve models.

\section{Gaussian Processes Degeneracies}
\label{appendix:gp_degen}

\setcounter{figure}{0}
\setcounter{table}{0}

\renewcommand{\thefigure}{B\arabic{figure}}
\renewcommand{\thetable}{B\arabic{table}}

\begin{figure*}[htb!]
    \centering
    \includegraphics[width=0.85\textwidth]{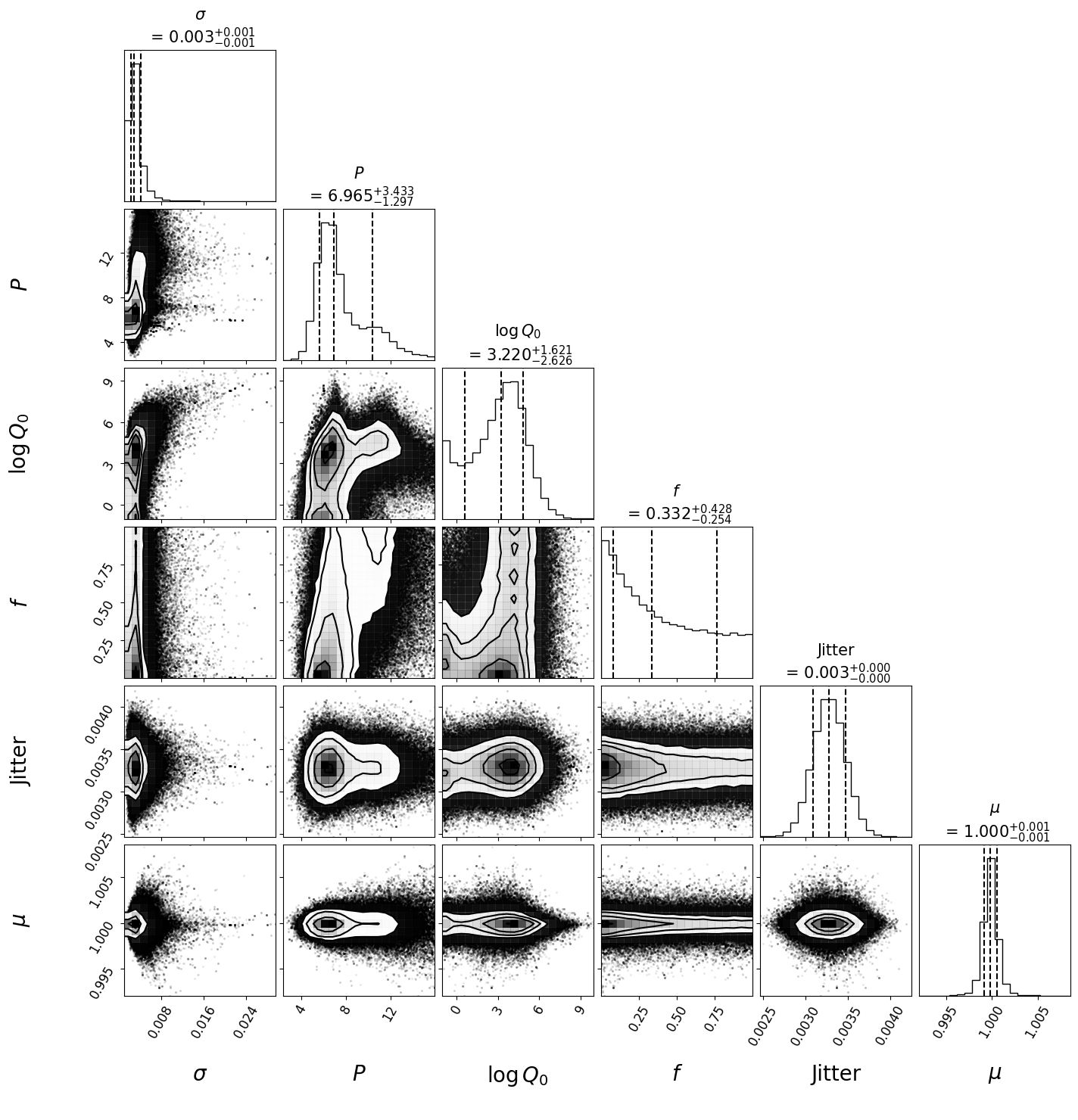}
    \caption{Posterior distribution of the GP model fit to the 0.8-1.0 $\mu$m bin light curve with the 16th, 50th, and 84th percentiles labeled.} \label{fig:0.8-1.0_corner}
\end{figure*}

\begin{figure*}[htb!]
    \centering
    \includegraphics[width=0.85\textwidth]{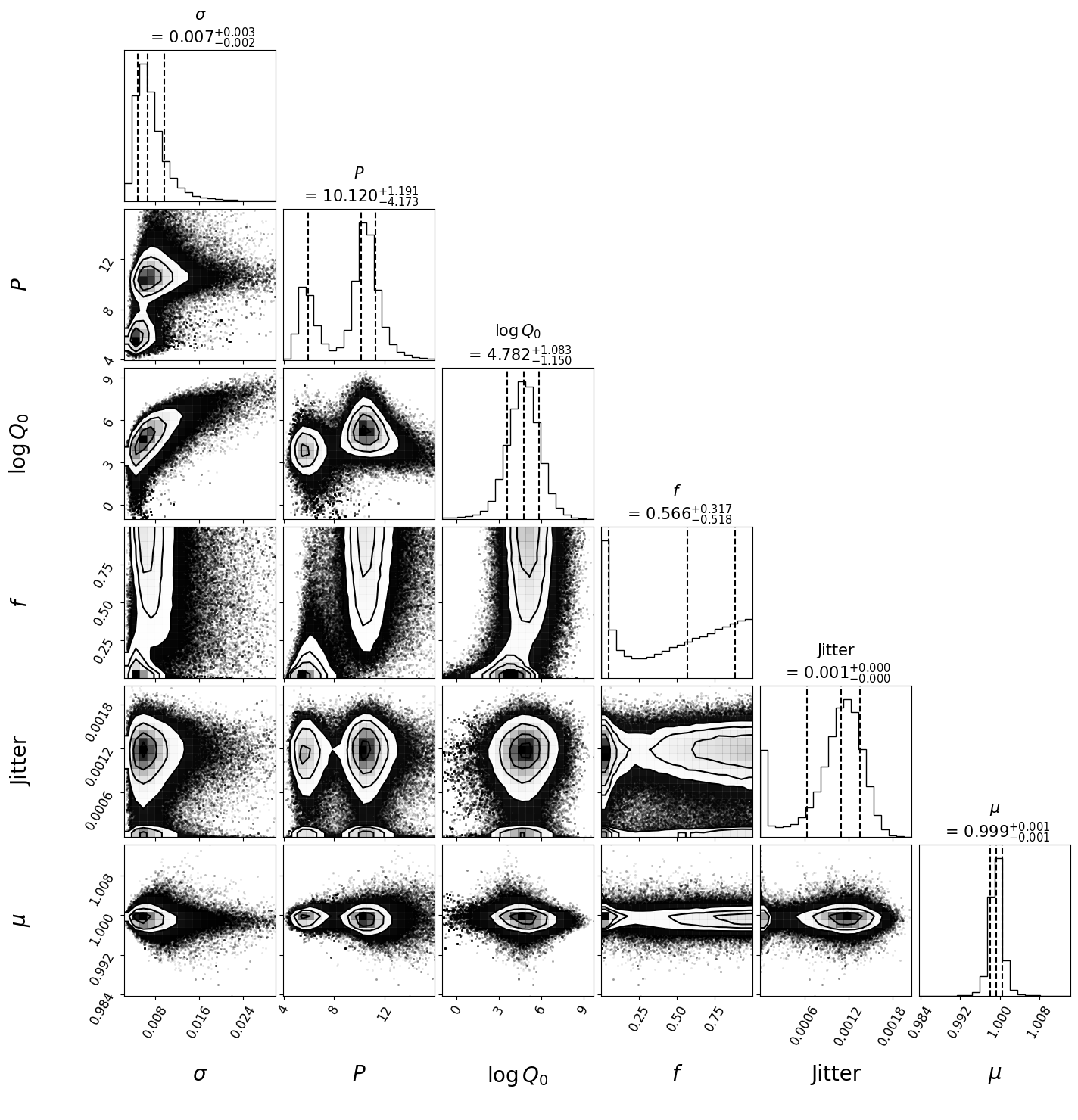}
    \caption{Posterior distribution of the GP model fit to the 1.6-1.8 $\mu$m bin light curve with the 16th, 50th, and 84th percentiles labeled.} \label{fig:1.6-1.8_corner}
\end{figure*}

\begin{figure*}[htb!]
    \centering
    \includegraphics[width=0.85\textwidth]{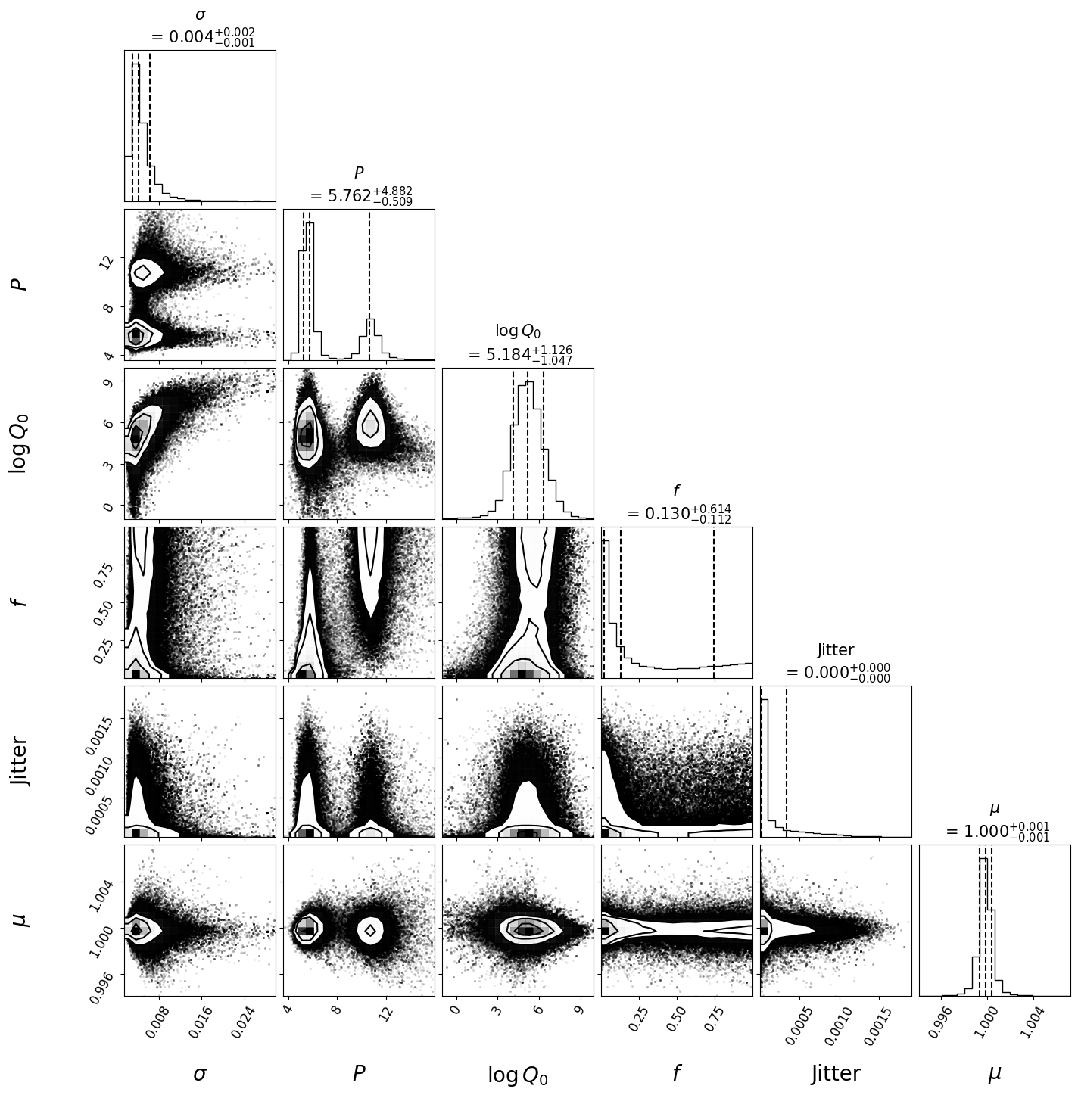}
    \caption{Posterior distribution of the GP model fit to the 1.8-2.0 $\mu$m bin light curve with the 16th, 50th, and 84th percentiles labeled.} \label{fig:1.8-2.0_corner}
\end{figure*}

\begin{figure*}[htb!]
    \centering
    \includegraphics[width=0.85\textwidth]{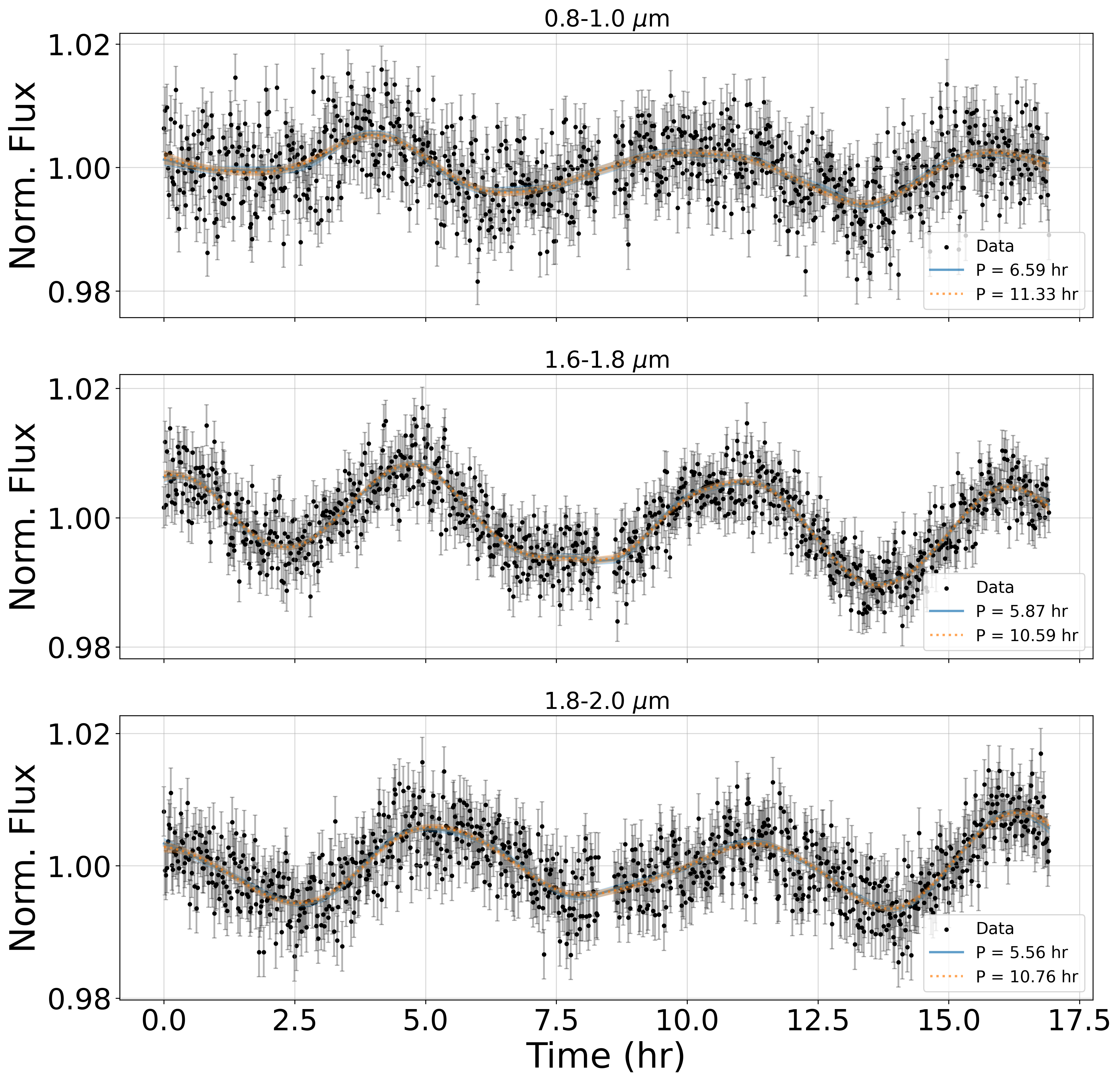}
    \caption{Light curves for the $0.8-1.0$ $\mu$m, $1.6-1.8$ $\mu$m, and $1.8-2.0$ $\mu$m bins with the GP models for both period solutions overplotted. The best-fit models for both period solutions overlap closely for each wavelength bin, visualizing the degeneracies of period solutions at these wavelengths.} \label{fig:gp_bimodal}
\end{figure*}

Within our GP modeling analysis, we identify three wavelength bins which exhibit bimodal peaks in their period posterior distribution: $0.8-1.0$ $\mu$m, $1.6-1.8$ $\mu$m, and $1.8-2.0$ $\mu$m. We present the resulting posterior distributions of these three GP model fits in Figure \ref{fig:0.8-1.0_corner}, \ref{fig:1.6-1.8_corner}, and \ref{fig:1.8-2.0_corner} to highlight the degeneracy of period solutions within these wavelength bins. We show the light curves overplotted with the GP model solutions for these wavelength bins in Figure \ref{fig:gp_bimodal}, visualizing how their light curve shapes and uncertainties present difficulties in distinguishing between $\sim12$ hr and $\sim6$ hr period solutions.

\bibliography{sample701}{}
\bibliographystyle{aasjournal}



\end{document}